\documentclass[10pt, conference, letterpaper]{ IEEEtran}
\IEEEoverridecommandlockouts
\usepackage{cite}
\usepackage{amsmath,amssymb,amsfonts,mathtools}
\usepackage{amsthm}
\usepackage{algorithm}
\usepackage{array}
\usepackage[caption=false,font=normalsize,labelfont=sf,textfont=sf]{subfig}
\usepackage{algorithmic}
\usepackage{graphicx}
\usepackage{textcomp}
\usepackage{xcolor}
\usepackage{textcomp}
\usepackage{stfloats}
\usepackage{url}
\usepackage{verbatim}

\usepackage{bm}
\newtheorem{theorem}{Theorem}

\newtheorem{lemma}{Lemma}

\newtheorem{example}{Example}
\newtheorem{assumption}{Assumption}

\usepackage{xcolor}
\usepackage{hyperref}

\usepackage{siunitx}
\usepackage{enumerate}
\usepackage{booktabs}
\usepackage{tabularx}
\usepackage{multirow}
\usepackage{makecell}
\usepackage{diagbox}

\def\BibTeX{{\rm B\kern-.05em{\sc i\kern-.025em b}\kern-.08em
    T\kern-.1667em\lower.7ex\hbox{E}\kern-.125emX}}

\begin{document}

\title{Bilevel Decision-Focused Spectrum Cartography for Robust Power Control in LEO Satellite Networks}

%\title{CartoPower: Bilevel Decision-Focused Spectrum Cartography for Robust Spatial Interference Management in LEO Satellite Networks}

\author{\IEEEauthorblockN{Liping Tao}
\IEEEauthorblockA{\textit{Nanyang Technological University} \\
Singapore \\
liping.tao@163.com}
\and
\IEEEauthorblockN{Chee Wei Tan}
\IEEEauthorblockA{\textit{Nanyang Technological University} \\
Singapore \\
cheewei.tan@ntu.edu.sg}
}

\maketitle

\begin{abstract}
Spectrum cartography reconstructs spatial radio-frequency maps from sparse measurements and supports interference-aware resource allocation in beam-hopping Low Earth Orbit (LEO) satellite networks. Conventional cartography, however, optimizes reconstruction accuracy independently of the downstream task, so a map with small average error may still induce unreliable power-allocation decisions at interference-sensitive locations. This paper proposes \textit{CartoPower}, a bilevel decision-focused spectrum-cartography framework for robust spatial interference management. The lower level optimizes transmit power under cartography-dependent spatial constraints accounting for estimated propagation gains and spatially varying uncertainty, while the upper level trains the cartography using the resulting Weighted Sum Rate (WSR) and reference-field threshold violation under measurement consistency. To solve the nonconvex lower level, we introduce a smooth conservative approximation of the robust max gauge and a feasibility-preserving fixed-point method whose iterates have stationary accumulation points under stated conditions. We differentiate its stationarity system through a bordered Karush--Kuhn--Tucker (KKT) adjoint solve, enabling end-to-end bilevel training without unrolling. Across five synthetic scenes, CartoPower reduces reference-field threshold violation by 6.35\% on average relative to reconstruction-first cartography, with an average WSR loss of only 0.22\%, while maintaining accurate implicit hypergradients and stable numerical behavior across the tested problem sizes.
\end{abstract}


\section{Introduction}
\label{sec:intro}
Low Earth Orbit (LEO) satellite constellations are becoming a key component of next-generation global broadband infrastructure \cite{al2022next,del2019technical}. Their lower orbital altitudes reduce propagation delay and support high-capacity services across geographically distributed regions \cite{bhattacherjee2019network,kodheli2021satellite}. To accommodate heterogeneous and time-varying traffic, multibeam systems increasingly employ beam hopping, activating only a subset of beams in each scheduling slot \cite{chen2023next,hu2020dynamic,angeletti2006beam,anzalchi2009beam}. Although beam hopping improves resource utilization, spectrum reuse among simultaneously active neighboring beams creates both inter-link and spatially distributed interference. Reliable resource allocation must therefore manage interference across a protected region, rather than only at served receivers \cite{zhang2025evaluating,tao2026learningSC}.

\begin{figure}[t]
    \centering
    \includegraphics[width=0.99\columnwidth]{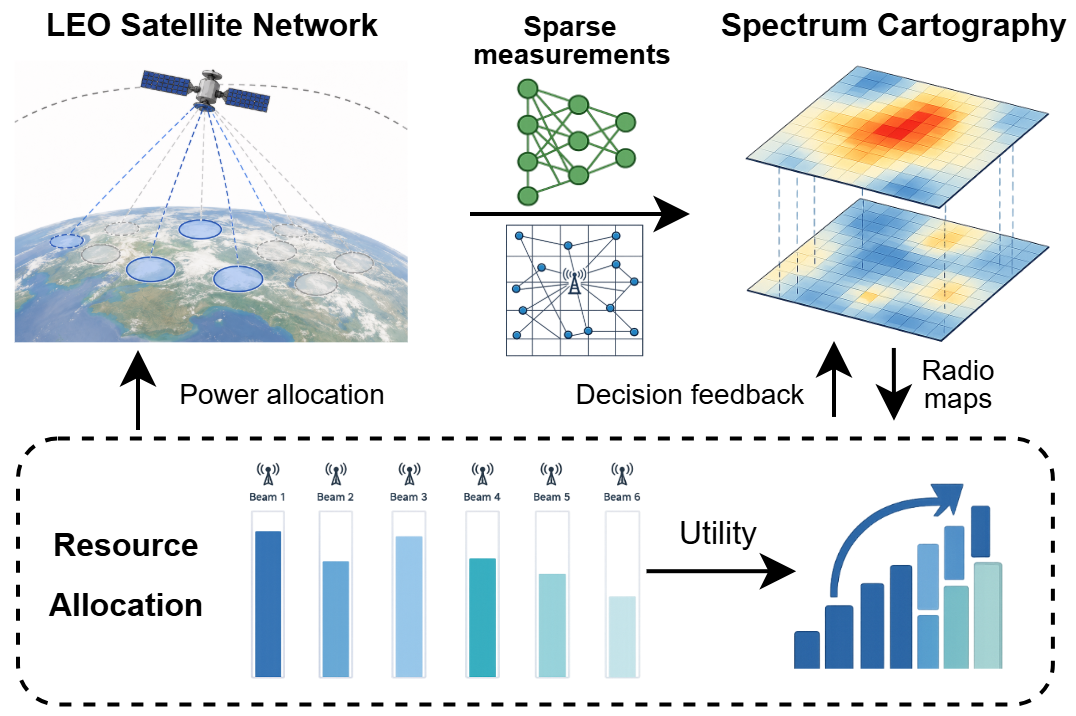}
    \caption{Conceptual interaction among beam-hopping LEO operation, spectrum cartography, and resource allocation. Radio maps reconstructed from sparse measurements guide power allocation, while decision feedback closes the loop between cartography and downstream control.}
    \label{fig:CartoPower_intro}
\end{figure}

Classical power-control formulations are largely link-centric: channel gains describe served and interfering links through a finite coupling matrix, with constraints typically imposed on link-level powers, Signal-to-Interference-plus-Noise Ratios (SINRs), or rates \cite{chiang2005gpcs,boyd2002optimal,tan2013fast,huang2022coordinated}. Such formulations do not directly capture aggregate interference over protected locations lacking receiver feedback or instantaneous channel-state information. Spectrum cartography addresses this limitation by reconstructing continuous radio-frequency fields from sparse and noisy measurements \cite{romero2022radio,bazerque2010distributed}, enabling candidate power allocations to be evaluated throughout the protected region. However, measurement noise, sparse sampling, and interpolation errors introduce spatial uncertainty; if ignored, underestimated propagation gains may cause violations at critical locations \cite{shrestha2023spectrum,romero2017learning}. Fig.~\ref{fig:CartoPower_intro} illustrates how sparse measurements, radio maps, and resource-allocation decisions form a closed-loop spatial interference-management pipeline.

\textit{Motivation.}
A fundamental limitation is the reconstruction-first pipeline, in which cartography models are trained for map fidelity or sensing objectives independently of downstream power control \cite{levie2021radiounet,viet2025spatial,shrestha2023spectrum,jaensch2026radio}. Such objectives need not align with downstream decision quality \cite{elmachtoub2022smart,donti2017task,wilder2019melding,mandi2024decision}. Conventional reconstruction objectives typically aggregate prediction errors without explicitly accounting for their downstream decision impact. However, spatial errors near active interference constraints can disproportionately affect the resulting power allocation. Underestimating propagation gains may artificially enlarge the feasible set and lead to interference violations, whereas overestimating them may unnecessarily restrict feasible power allocations and sacrifice communication utility. Thus, low reconstruction error need not imply high-quality downstream decisions, motivating cartography training based on induced decision quality.

Concretely, we formulate a decision-focused \textit{bilevel optimization} framework~\cite{sinha2018review}, where learned propagation and uncertainty fields define a robust feasible set and the resulting power allocation determines utility and spatial protection. The lower level optimizes transmit power under robust spatial constraints, while the upper level updates the cartography to balance communication utility and reference-field interference protection subject to measurement consistency. A distinctive feature of this formulation is that the learned quantities parameterize the lower-level feasible set rather than its objective. This constraint-dependent coupling, together with the nonconvexity of the lower-level problem and the computational cost of differentiating through iterative solvers, poses substantial challenges for end-to-end learning. These challenges motivate a feasibility-preserving lower-level solver and implicit differentiation~\cite{ji2021bilevel,valenzuela2025centralized,franceschi2018bilevel}.

\vspace{1mm}
\textit{Contributions.}
We propose \textit{CartoPower}, a bilevel decision-focused spectrum-cartography framework for robust spatial interference management in LEO satellite networks. Its upper level trains the cartography through the induced resource-allocation decisions, while the lower level solves a cartography-dependent robust power-control problem. We instantiate this framework with Weighted Sum Rate (WSR) maximization~\cite{christensen2008weighted,tan2013fast} under cartography-dependent robust spatial constraints. Our main contributions are:
\begin{itemize}
    \item We formulate a bilevel framework in which the lower level maximizes WSR under cartography-dependent robust spatial constraints, while the upper level trains the cartography to balance utility and reference-field protection subject to measurement consistency.

    \item We develop a feasibility-preserving lower-level solver based on a smooth max-gauge approximation, a normalized fixed-point iteration, and a WSR-oriented tangent update. Under the stated regularity conditions, the solver generates a nondecreasing utility sequence whose accumulation points are stationary for the smooth problem.

    \item We derive an implicit hypergradient through a bordered Karush--Kuhn--Tucker (KKT) adjoint system \cite{boyd2004convex,tao2026learning}, avoiding solver unrolling and explicit sensitivity matrices. Numerical experiments demonstrate improved reference-field interference protection with marginal WSR loss, accurate implicit hypergradients, and stable numerical performance across the tested spatial-grid sizes, link dimensions, and smoothing orders.
\end{itemize}

\section{Related Work}
\label{sec:related-work}

\subsection{Spectrum Cartography}
Spectrum cartography reconstructs spatial radio-frequency fields from sparse measurements using kriging, kernel learning, matrix completion, and deep neural networks~\cite{romero2022radio,sato2017kriging,shrestha2022deep}. RadioUNet enables fast convolutional prediction from environmental information and optional measurements~\cite{levie2021radiounet}, while STORM supports gridless estimation and active sensing~\cite{viet2025spatial}. Uncertainty-aware surveying estimates radio and uncertainty maps to guide measurement acquisition~\cite{shrestha2023spectrum}, and differentiable coverage predictors have been used to optimize antenna orientations~\cite{jaensch2026radio}. Whereas these works primarily address map reconstruction, measurement acquisition, or coverage-oriented control, CartoPower learns propagation and uncertainty fields according to their impact on downstream robust power allocation.

\subsection{Spatial Interference Management}
Dynamic spectrum access requires secondary transmissions to satisfy spatial interference limits at incumbent receivers~\cite{zhao2007survey}. Cooperative sensing has been used to construct space--frequency maps for spatial reuse and power adaptation~\cite{bazerque2010distributed}, while transmitter-specific propagation fields provide a basis for aggregate interference evaluation~\cite{romero2017learning}. CartoPower builds on this cartographic view by incorporating learned propagation fields and spatially varying uncertainty into robust power-allocation constraints.

\subsection{Weighted Sum-Rate Maximization}
Weighted sum-rate maximization is generally nonconvex~\cite{christensen2008weighted,zheng2013maximizing}. Classical approaches exploit SINR balancing and Perron--Frobenius theory~\cite{boyd2002optimal}, while Tan et al.~\cite{tan2013fast} connected max--min weighted SINR control to WSR maximization and developed fast normalized fixed-point algorithms. Other approaches employ fractional programming, block coordinate descent, or successive convex approximation~\cite{guo2020weighted}. For LEO satellite systems, first-order convex approximations have been applied to joint precoding and power allocation under imperfect CSI and SIC~\cite{gao2021sum}. More recently, Tan et al.~\cite{tan2026diffract} integrate standard interference functions~\cite{yates1995framework} with differentiable programming~\cite{blondel2024elements,tao2026learning} via algorithm unrolling for wireless utility maximization. CartoPower addresses WSR maximization under learned robust spatial constraints and differentiates the resulting stationary solution implicitly without solver unrolling.

\subsection{Bilevel Optimization}
Bilevel optimization captures upper-level objectives that depend on parameterized lower-level solutions~\cite{sinha2018review}, with hypergradients commonly computed by iterative or implicit differentiation~\cite{ji2021bilevel}. Wireless applications include task-aware sample selection~\cite{sun2022learning} and learning surrogate utilities through network utility maximization~\cite{ji2023network}. In contrast, CartoPower learns propagation and uncertainty fields that parameterize the feasible set of a nonconvex robust WSR problem, with hypergradients obtained through implicit differentiation of the lower-level stationarity system.

\begin{figure*}[t]
\centering
\includegraphics[width=\linewidth]{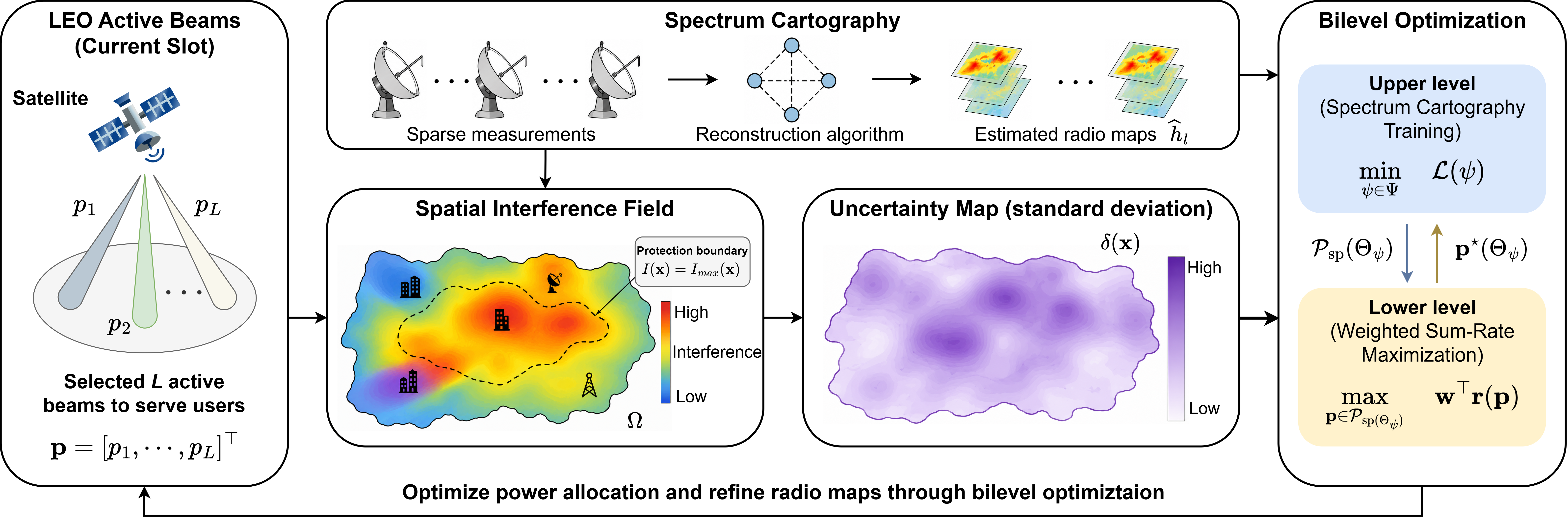}
\caption{System model for decision-focused spectrum cartography in beam-hopping LEO satellite networks. Nominal propagation and uncertainty maps reconstructed from sparse measurements define robust spatial constraints for weighted sum-rate power allocation and are refined through bilevel optimization.}
\label{fig:CartoPower_model}
\end{figure*}

\section{Bilevel Decision-Focused Formulation}
\label{sec:formulation}
Consider a beam-hopping LEO satellite network in which a scheduler activates $L$ beams in each time slot (cf.~Fig.~\ref{fig:CartoPower_model}). Each active link corresponds to an illuminated ground cell, while the protected locations represent incumbent or adjacent-system receivers subject to aggregate-interference limits. Let $\mathbf p=[p_1,\ldots,p_L]^\top\in\mathbb R_+^L$ denote the transmit-power vector. The achievable rate of link $l$ is \cite{chiang2005gpcs,tan2015optimal,tan2011nonnegative}:
\begin{equation}
r_l(\mathbf p)
=
\log\Bigl(
1+
\frac{G_{ll}p_l}
{\sum_{j\neq l}G_{lj}p_j+\sigma_l^2}
\Bigr),
\label{eq:rate_model}
\end{equation}
where $G_{ll}>0$ is the desired-link gain, $G_{lj}\geq0$ is the cross-link interference gain, and $\sigma_l^2>0$ is the receiver noise power. 

Define $\mathbf r(\mathbf p)=[r_1(\mathbf p),\ldots,r_L(\mathbf p)]^\top$ and $U(\mathbf p)=\mathbf w^\top\mathbf r(\mathbf p)$, where $\mathbf w\in\mathbb R_{>0}^L$ contains the scheduling weights. The link-level gains $\{G_{ll},G_{lj}\}$ are known to the scheduler, whereas the propagation and uncertainty fields toward the protected environment are reconstructed through spectrum cartography. Let $\psi=(\psi_h,\psi_\delta)$ denote the trainable parameters of the nominal and uncertainty fields, respectively, collectively represented by $\Theta_\psi$. These fields may be parameterized by differentiable cartography models with nonnegative outputs and jointly define the robust feasible set $\mathcal P_{\mathrm{sp}}(\Theta_\psi)$. We constrain $\psi\in\Psi\coloneqq\Psi_{\mathrm{data}}\times\Psi_\delta$, where
$\Psi_{\mathrm{data}}\coloneqq
\{\psi_h:\mathcal E_{\mathrm{SC}}(\psi_h)\leq\varepsilon_{\mathrm{SC}}\}$
and
$\Psi_\delta\coloneqq
\{\psi_\delta:\|\psi_\delta\|_2\leq\varepsilon_\delta\}$.
Here, $\mathcal E_{\mathrm{SC}}$ is the measurement-fitting residual, and $\varepsilon_{\mathrm{SC}},\varepsilon_\delta>0$ are prescribed tolerances. The former constraint maintains consistency with the sparse measurements, while the latter limits the magnitude of the uncertainty-field parameters during decision-focused training.

\subsection{Robust Spatial Interference Constraint}
\label{subsec:robust_constraint}
The simultaneously active beams induce a spatially varying aggregate interference field over the coverage region $\Omega\subseteq\mathbb R^2$, given by $I(x;\mathbf p)=\sum_{l=1}^{L}p_l h_l(x)$ for $x\in\Omega$, where $h_l(x)\geq0$ is the propagation gain from beam $l$ to location $x$. Since spectrum cartography reconstructs the propagation fields from sparse and noisy measurements, we model $h_l(x)=\widehat h_l(x;\Theta_\psi)+e_l(x)$ \cite{romero2022radio,shrestha2023spectrum}, where $\widehat h_l(x;\Theta_\psi)$ is the reconstructed field and $e_l(x)$ is the estimation error. The aggregate interference then becomes:
\begin{equation}
I(x;\mathbf p)
=
\sum_{l=1}^{L}p_l\widehat h_l(x;\Theta_\psi)
+
Z(x;\mathbf p),
\quad
Z(x;\mathbf p)
\triangleq
\sum_{l=1}^{L}p_l e_l(x).
\label{eq:interference_field_whole}
\end{equation}

For the uncertainty model, reconstruction errors are assumed to be zero-mean and uncorrelated across beams, i.e.,
\begin{equation}
\mathbb E[e_l(x)]=0,\quad
\mathbb E[e_l(x)e_j(x)]=0,\quad j\ne l.
\label{eq:error_assumption}
\end{equation}
Let $\delta_l^2(x;\Theta_\psi)\triangleq\mathbb E[e_l^2(x)]$ denote the model-predicted error variance. Since $\mathbb E[Z(x;\mathbf p)]=0$ and the cross terms vanish, the standard deviation of the aggregate interference error is:
\begin{align}
\Delta(x;\mathbf p,\Theta_\psi)
&=\sqrt{\operatorname{Var}(Z(x;\mathbf p))}
=\Bigl(\sum_{l=1}^{L}
p_l^2\delta_l^2(x;\Theta_\psi)\Bigr)^{1/2} \notag\\
&=\|\mathbf D(x;\Theta_\psi)\mathbf p\|_2,
\label{eq:aggregate_uncertainty}
\end{align}
where $\mathbf D(x;\Theta_\psi)=\operatorname{diag}(\delta_1(x;\Theta_\psi),\ldots,\delta_L(x;\Theta_\psi))$.

To protect the spatial interference environment, we define the ellipsoidal uncertainty set:
\begin{equation}
\mathcal U(x;\Theta_\psi)
=
\left\{
\mathbf D(x;\Theta_\psi)\mathbf u:
\|\mathbf u\|_2\leq\beta
\right\},
\label{eq:ellipsoidal_uncertainty}
\end{equation}
where $\beta>0$ controls the robustness level. Let $\mathbf e(x)=[e_1(x),\ldots,e_L(x)]^\top$. By the Cauchy--Schwarz inequality, the worst-case aggregate interference error over $\mathcal U(x;\Theta_\psi)$ satisfies:
\begin{equation}
\begin{aligned}
\sup_{\mathbf e(x)\in\mathcal U(x;\Theta_\psi)}
\mathbf p^\top\mathbf e(x)
&=
\sup_{\|\mathbf u\|_2\leq\beta}
\mathbf p^\top\mathbf D(x;\Theta_\psi)\mathbf u\\
&=
\beta\|\mathbf D(x;\Theta_\psi)\mathbf p\|_2.
\end{aligned}
\label{eq:worst_case_uncertainty}
\end{equation}

Accordingly, worst-case interference protection over the modeled uncertainty set is equivalent to:
\begin{equation}
\sum_{l=1}^{L}
p_l\widehat h_l(x;\Theta_\psi)
+
\beta
\|\mathbf D(x;\Theta_\psi)\mathbf p\|_2
\leq
I_{\max}(x),
\quad x\in\Omega,
\label{eq:robust_constraint_sublevel}
\end{equation}
where $I_{\max}(x)>0$ is the allowable interference threshold. The uncertainty margin accounts for both spatial variations in the predicted errors and their dependence on the power allocation.

For computational tractability, we discretize $\Omega$ as $\mathcal X=\{x_1,\ldots,x_M\}$ and define $\mathbf a_m(\Theta_\psi)=[\widehat h_1(x_m;\Theta_\psi),\ldots,\widehat h_L(x_m;\Theta_\psi)]^\top$ and $\mathbf D_m(\Theta_\psi)=\mathbf D(x_m;\Theta_\psi)$. Let $\bar p_l>0$ denote the maximum transmit power of link $l$. The resulting robust feasible set is:
\begin{equation}
\begin{aligned}
\mathcal P_{\mathrm{sp}}(\Theta_\psi)
=
\big\{
\mathbf p\in\mathbb R^L:\;
0\leq p_l\leq\bar p_l,\quad l=1,\ldots,L,
\\
\mathbf a_m^\top(\Theta_\psi)\mathbf p
+
\beta
\|\mathbf D_m(\Theta_\psi)\mathbf p\|_2
\leq I_{\max}(x_m),
\;
m=1,\ldots,M
\big\}.
\end{aligned}
\label{eq:robust_spatial_set}
\end{equation}
This finite-dimensional feasible set enforces robust interference protection at the prescribed spatial protection points. 
%Protection between grid points generally requires additional spatial regularity assumptions.

\begin{lemma}
\label{lem:soc}
For fixed $\Theta_\psi$, the robust feasible set $\mathcal P_{\mathrm{sp}}(\Theta_\psi)$ is nonempty, compact, and convex. Moreover, each spatial constraint in \eqref{eq:robust_spatial_set} is Second-Order-Cone (SOC) representable.
\end{lemma}

\begin{proof}
The zero-power allocation $\mathbf p=\mathbf 0$ satisfies all constraints, establishing nonemptiness. The spatial constraints are continuous in $\mathbf p$ and the box constraints define a closed and bounded set; hence, $\mathcal P_{\mathrm{sp}}(\Theta_\psi)$ is compact. Meanwhile, for fixed $\Theta_\psi$, $\mathbf a_m^\top(\Theta_\psi)\mathbf p$ is affine and $\|\mathbf D_m(\Theta_\psi)\mathbf p\|_2$ is convex in $\mathbf p$. Their sum is therefore convex, and its sublevel set is convex. Intersecting these spatial sublevel sets with the box constraints preserves convexity. Moreover, each spatial constraint can be equivalently expressed as:
\begin{equation}
\|\beta\mathbf D_m(\Theta_\psi)\mathbf p\|_2
\leq
I_{\max}(x_m)
-
\mathbf a_m^\top(\Theta_\psi)\mathbf p,
\end{equation}
which is a standard SOC constraint~\cite{boyd2004convex}.
\end{proof}

\begin{figure}[t]
\centering
\includegraphics[width=\linewidth]{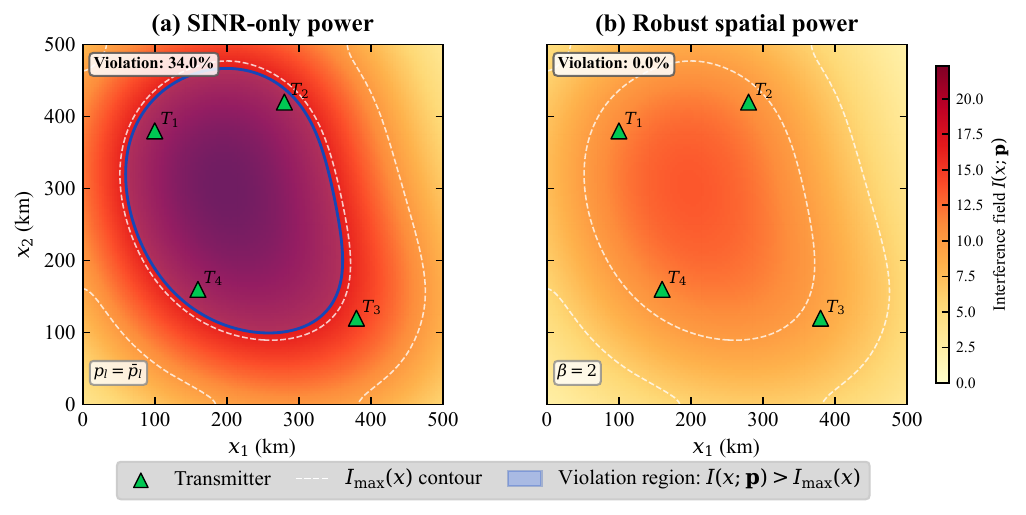}
\caption{Spatial interference fields under representative power-allocation strategies.
(a) A conventional link-oriented allocation causes approximately $34\%$ spatial violation.
(b) An uncertainty-aware spatially feasible allocation eliminates the violation region.
}
\label{fig:spatial_violation}
\end{figure}

\begin{example}
\label{ex:spatial_violation}
Consider $L=4$ active links over a $500\times500$~km$^2$ region, with $h_l(x)\propto\exp(-\|x-s_l\|^2/(2\gamma^2))$ and $\gamma=150$~km. A conventional full-power allocation with $p_l=\bar p_l$ ignores spatial protection and causes approximately $34\%$ of the region to exceed $I_{\max}(x)$ (cf.~Fig.~\ref{fig:spatial_violation} (a)). In this illustrative scenario, an allocation in $\mathcal P_{\mathrm{sp}}(\Theta_\psi)$ eliminates the observed violation region (cf.~Fig.~\ref{fig:spatial_violation} (b)). This shows that link-level operation alone does not ensure spatial protection and motivates regimes where spatial constraints materially affect power allocation.
\end{example}

\subsubsection{Spatial Violation Metric}
To evaluate spatial protection, we use a high-fidelity reference field $h_l^{\mathrm{eval}}(x_m)$ obtained from simulation or dense offline measurements. This reference field is available during offline training and evaluation but is not required during deployment. Define the reference-field aggregate interference as $I^{\mathrm{eval}}(x_m;\mathbf p)=\sum_{l=1}^{L}p_l h_l^{\mathrm{eval}}(x_m)$. We quantify spatial interference violation by:
\begin{equation}
\mathcal V_{\mathrm{sp}}^{\mathrm{eval}}(\mathbf p)
=
\frac{1}{M}
\sum_{m=1}^{M}
\left[
I^{\mathrm{eval}}(x_m;\mathbf p)-I_{\max}(x_m)
\right]_+^2 .
\label{eq:eval_violation}
\end{equation}
Unlike the lower-level robust constraints, this metric directly measures the mean squared threshold excess on the reference field without incorporating a predicted uncertainty margin.

\subsection{Bilevel Robust Sum-Rate Optimization}
\label{subsec:bilevel_wsr}

\subsubsection{Lower-Level Robust Power Allocation}
Given the cartography output $\Theta_\psi$, the lower level solves:
\begin{align}
\label{prob:max-sumrate}
\max_{\mathbf p \in \mathcal P_{\mathrm{sp}}(\Theta_\psi)}\quad&
U(\mathbf p)=\mathbf w^\top\mathbf r(\mathbf p).
\end{align}

By Lemma~\ref{lem:soc}, the feasible set $\mathcal P_{\mathrm{sp}}(\Theta_\psi)$ is nonempty, compact, and convex. Since $U(\mathbf p)$ is continuous, a global optimum of \eqref{prob:max-sumrate} exists. However, the SINR-based objective is generally nonconcave, making global optimization challenging. We let $\mathbf p^\star(\Theta_\psi)$ denote a global optimal solution of \eqref{prob:max-sumrate}.

\vspace{1mm}
\subsubsection{Upper-Level Decision-Focused Cartography Training}
The cartography is trained through the power allocation obtained from the lower-level problem:
\begin{equation}
\begin{aligned}
\min_{\psi\in\Psi}\quad
&\mathcal L(\psi):={}
-
U\!\left(\mathbf p^\star(\Theta_\psi)\right)
+
\rho\,
\mathcal V_{\mathrm{sp}}^{\mathrm{eval}}
\!\left(\mathbf p^\star(\Theta_\psi)\right)
\\
\mathrm{s.t.}\quad&
\mathbf p^\star(\Theta_\psi)
\in
\arg\max_{\mathbf p\in\mathcal P_{\mathrm{sp}}(\Theta_\psi)}
U(\mathbf p).
\end{aligned}
\label{prob:max_bilevel}
\end{equation}
Here, $\rho>0$ balances communication utility and reference-field interference protection. The formulation enables scene-specific cartography refinement through decision feedback under measurement consistency.

\vspace{1mm}
\subsubsection{Hypergradient Formulation}
Since $\mathcal L(\psi)$ depends on $\psi$ through $\mathbf p^\star(\Theta_\psi)$, assuming that the selected solution mapping is locally differentiable, the chain rule yields:
\begin{equation}
\nabla_{\psi}\mathcal L
=
\left(
\frac{\partial\Theta_\psi}{\partial\psi}
\right)^{\!\top}
\left(
\frac{\partial\mathbf p^\star}{\partial\Theta}
\right)^{\!\top}
\nabla_{\mathbf p^\star}\mathcal L .
\label{eq:hypergradient}
\end{equation}
Here, $\partial\mathbf p^\star/\partial\Theta$ is the sensitivity of the selected lower-level solution.

\section{CartoPower Framework}
\label{sec:cartopower}
\begin{figure}[t]
    \centering
    \includegraphics[width=0.98\columnwidth]{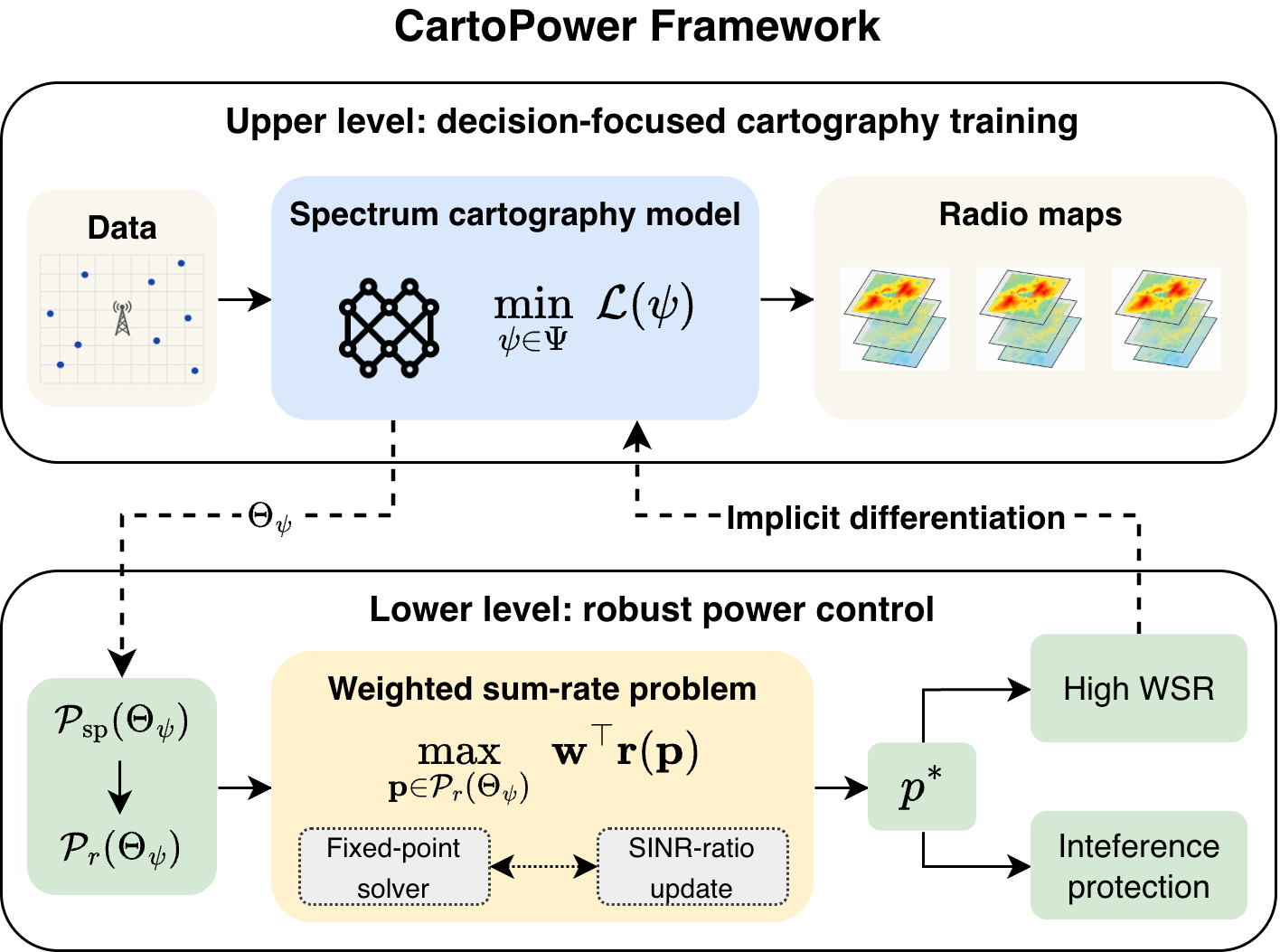}
    \caption{Overview of CartoPower framework. The upper level trains the spectrum cartography through downstream decision quality, while the lower level solves robust weighted sum-rate power control and returns implicit hypergradients for end-to-end optimization.}
    \label{fig:cartopower-framework}
\end{figure}

We propose \textbf{CartoPower}, a decision-focused bilevel framework that jointly trains spectrum cartography and robust power control. Rather than globally solving the original lower-level problem \eqref{prob:max-sumrate}, CartoPower replaces $\mathcal P_{\mathrm{sp}}(\Theta)$ with a smooth conservative approximation $\mathcal P_r(\Theta)\subseteq\mathcal P_{\mathrm{sp}}(\Theta)$ and computes a stationary solution via a fixed-point method. Throughout this section, $\mathbf p^\star(\Theta)$ denotes the stationary solution of the smooth problem selected by the proposed solver. The upper-level objective and its hypergradient are evaluated along this solution mapping (cf.~Fig.~\ref{fig:cartopower-framework} and Algorithm~\ref{alg:cartopower}).

\subsection{Smooth-Gauge Reformulation}
\label{subsec:cartopower_gauge}
The SINR in \eqref{eq:rate_model} can be written as:
\begin{equation}
\gamma_l(\mathbf p)
=
\frac{p_l}{(\mathbf F\mathbf p)_l+v_l},
\qquad
r_l(\mathbf p)
=
\log\!\left(1+\gamma_l(\mathbf p)\right),
\label{eq:cartopower_sinr}
\end{equation}
where $F_{lj} = \frac{G_{lj}}{G_{ll}}$ for $j\neq l$, $F_{ll}=0$, and $v_l = \frac{\sigma_l^2}{G_{ll}}>0$. For each protection point $m$, define:
\begin{equation}
f_m(\mathbf p;\Theta)
=
\mathbf a_m^\top(\Theta)\mathbf p
+
\beta
\|\mathbf D_m(\Theta)\mathbf p\|_2,
\quad
I_m
=
I_{\max}(x_m).
\label{eq:cartopower_spatial_term}
\end{equation}

\begin{assumption}
\label{as:cartopower}
We assume $\mathbf F\geq\mathbf0$ with zero diagonal, $\mathbf v,\mathbf w,\bar{\mathbf p}>\mathbf0$, $\mathbf a_m(\Theta)\geq\mathbf0$, $\mathbf D_m(\Theta)$ is nonnegative diagonal, and $I_m>0$ for all $m$. The subsequent stationary-solution analysis focuses on strictly positive power allocations $\mathbf p^\star>\mathbf0$.
\end{assumption}

Collect the normalized spatial and box constraints as:
\begin{equation}
\begin{aligned}
&g_m(\mathbf p;\Theta)
=
\frac{f_m(\mathbf p;\Theta)}{I_m},
&&m=1,\ldots,M,\\
&g_{M+l}(\mathbf p;\Theta)
=
\frac{p_l}{\bar p_l},
&&l=1,\ldots,L,
\end{aligned}
\label{eq:normalized_gauge_terms}
\end{equation}
where $J=M+L$ is the total number of normalized constraints. Then the exact gauge of the original robust feasible set is:
\begin{equation}
g_\infty(\mathbf p;\Theta)
=
\max_{1\leq j\leq J}g_j(\mathbf p;\Theta),
\label{eq:exact_gauge}
\end{equation}
so that $\mathcal P_{\mathrm{sp}}(\Theta)=\{\mathbf p\geq\mathbf0: g_\infty(\mathbf p;\Theta)\leq1\}$.

The maximum in \eqref{eq:exact_gauge} is generally nonsmooth when multiple constraints attain the maximum. To obtain a smooth conservative approximation, we introduce:
\begin{equation}
g_r(\mathbf p;\Theta)
=
\Bigl(
\sum_{j=1}^{J}
g_j(\mathbf p;\Theta)^r
\Bigr)^{1/r},
\qquad
r>1,
\label{eq:smooth_gauge}
\end{equation}
and define $\mathcal P_r(\Theta)=\{\mathbf p\geq\mathbf0:g_r(\mathbf p;\Theta)\leq1\}$.

For fixed $\Theta$, each spatial term is smooth on $\mathbb R_{>0}^L$: if $\mathbf D_m(\Theta)\neq\mathbf0$, then $\mathbf D_m(\Theta)\mathbf p\neq\mathbf0$ for $\mathbf p>\mathbf0$; otherwise, the corresponding uncertainty term is identically zero. Each normalized constraint is either strictly positive on this domain or identically zero. Since the normalized box terms are strictly positive, $g_r(\mathbf p;\Theta)$ is smooth on $\mathbb R_{>0}^L$.

\begin{lemma}
\label{lem:gauge_approx}
For every $\mathbf p\geq\mathbf0$ and $r>1$,
\begin{equation}
g_\infty(\mathbf p;\Theta)
\leq
g_r(\mathbf p;\Theta)
\leq
J^{1/r}g_\infty(\mathbf p;\Theta).
\label{eq:gauge_bound}
\end{equation}
Consequently, we get:
\begin{equation}
J^{-1/r}\mathcal P_{\mathrm{sp}}(\Theta)
\subseteq
\mathcal P_r(\Theta)
\subseteq
\mathcal P_{\mathrm{sp}}(\Theta).
\label{eq:feasible_set_inclusions}
\end{equation}
Moreover, for any $\mathbf p$ satisfying $g_r(\mathbf p;\Theta)=1$, the inward gauge gap $\Delta_g(\mathbf p;\Theta)\coloneqq 1-g_\infty(\mathbf p;\Theta)$ satisfies:
\begin{equation}
0\leq\Delta_g(\mathbf p;\Theta)
\leq1-J^{-1/r}.
\label{eq:gauge_gap_bound}
\end{equation}
\end{lemma}

\begin{proof}
Let $\mathbf g(\mathbf p;\Theta)=(g_1(\mathbf p;\Theta),\ldots,g_J(\mathbf p;\Theta))^\top\geq\mathbf0$. By definition,
\begin{align}
g_\infty(\mathbf p;\Theta)
&=\|\mathbf g(\mathbf p;\Theta)\|_\infty
=\max_{1\leq j\leq J} g_j(\mathbf p;\Theta), \\ 
g_r(\mathbf p;\Theta)
&=\|\mathbf g(\mathbf p;\Theta)\|_r
=\bigl(\sum_{j=1}^{J}g_j^r(\mathbf p;\Theta)\bigr)^{1/r}.
\end{align}

Let $j^\star\in\arg\max_j g_j(\mathbf p;\Theta)$. Then:
\begin{equation}
\begin{aligned}
g_\infty^r(\mathbf p;\Theta)
=
g_{j^\star}^r(\mathbf p;\Theta)
\leq
\sum_{j=1}^{J}g_j^r(\mathbf p;\Theta)
\leq
Jg_\infty^r(\mathbf p;\Theta).
\end{aligned}
\end{equation}
Taking the $r$th root proves \eqref{eq:gauge_bound}.

For any $\mathbf p\in\mathcal P_r(\Theta)$, \eqref{eq:gauge_bound} gives $g_\infty(\mathbf p;\Theta)\leq g_r(\mathbf p;\Theta)\leq1$, which implies $\mathcal P_r(\Theta)\subseteq\mathcal P_{\mathrm{sp}}(\Theta)$. Conversely, for any $\mathbf p\in\mathcal P_{\mathrm{sp}}(\Theta)$, positive homogeneity of $g_r$ gives:
\begin{equation}
\begin{aligned}
g_r(J^{-1/r}\mathbf p;\Theta)
=
J^{-1/r}g_r(\mathbf p;\Theta)
\leq
g_\infty(\mathbf p;\Theta)
\leq1.
\end{aligned}
\end{equation}
Hence, $J^{-1/r}\mathcal P_{\mathrm{sp}}(\Theta)\subseteq\mathcal P_r(\Theta)$, establishing \eqref{eq:feasible_set_inclusions}.

Finally, if $g_r(\mathbf p;\Theta)=1$, \eqref{eq:gauge_bound} implies $J^{-1/r}\leq g_\infty(\mathbf p;\Theta)\leq1$. Subtracting from one yields \eqref{eq:gauge_gap_bound}.
\end{proof}

For fixed $J$, the approximation tightens as $r$ increases because $J^{1/r}\to1$. However, large $r$ concentrates the gauge-gradient weights on the largest normalized constraint terms and may worsen numerical conditioning. We therefore treat $r$ as an approximation--conditioning parameter and solve:
\begin{equation}
\max_{\mathbf p\in\mathcal P_r(\Theta)}
U(\mathbf p)
=
\sum_{l=1}^{L}
w_l\log\!\left(1+\gamma_l(\mathbf p)\right).
\label{prob:smooth_wsr}
\end{equation}

As specified at the beginning of this section, $\mathbf p^\star(\Theta)$ denotes the stationary solution of \eqref{prob:smooth_wsr} selected by the proposed solver. Any strictly positive stationary solution must satisfy $g_r(\mathbf p^\star;\Theta)=1$. Otherwise, $g_r(\mathbf p^\star;\Theta)<1$. By positive homogeneity, the scaled allocation $\alpha\mathbf p^\star$ remains feasible for $\alpha>1$ sufficiently close to one. Moreover,
\begin{equation}
\frac{\mathrm d\gamma_l(\alpha\mathbf p^\star)}
{\mathrm d\alpha}
=
\frac{p_l^\star v_l}
{\left[\alpha(\mathbf F\mathbf p^\star)_l+v_l\right]^2}
>0.
\label{eq:sinr_radial_monotonicity}
\end{equation}
Since $\mathbf w>\mathbf0$, we have:
\begin{equation}
\left.
\frac{\mathrm d U(\alpha\mathbf p^\star)}
{\mathrm d\alpha}
\right|_{\alpha=1}
=
\nabla U(\mathbf p^\star)^\top\mathbf p^\star
>0.
\end{equation}
Thus, $\mathbf p^\star$ admits a feasible ascent direction, contradicting first-order stationarity. Hence, $g_r(\mathbf p^\star;\Theta)=1$.

\begin{lemma}
\label{lem:gr_monotone_norm}
For fixed $\Theta$ and $r>1$, define:
\begin{align}
\widetilde g_r(\mathbf p;\Theta)
=
\Big[
&\sum_{m=1}^{M}
\Bigl(
\frac{
\mathbf a_m^\top(\Theta)|\mathbf p|
+
\beta\|\mathbf D_m(\Theta)\mathbf p\|_2
}{I_m}
\Bigr)^r
\notag\\
&+
\sum_{l=1}^{L}
\Bigl(\frac{|p_l|}{\bar p_l}\Bigr)^r
\Big]^{1/r}.
\label{eq:extended_smooth_gauge}
\end{align}
Then $\widetilde g_r(\cdot;\Theta)$ is a monotone norm on $\mathbb R^L$, and $\widetilde g_r(\mathbf p;\Theta)=g_r(\mathbf p;\Theta)$ for $\mathbf p\geq\mathbf0$.
\end{lemma}

\begin{proof}
All components in \eqref{eq:extended_smooth_gauge} are nonnegative, and the normalized box terms yield:
\begin{equation}
\widetilde g_r(\mathbf p;\Theta)
\geq
\Bigl(
\sum_{l=1}^{L}
\bigl|\frac{p_l}{\bar p_l}\bigr|^r
\Bigr)^{1/r}.
\end{equation}

Since $\bar p_l>0$ for all $l$, $\widetilde g_r(\mathbf p;\Theta)=0$ if and only if $\mathbf p=\mathbf0$, establishing positive definiteness. Moreover, for any $\alpha\in\mathbb R$, $|\alpha\mathbf p|=|\alpha||\mathbf p|$ and $\|\mathbf D_m(\Theta)(\alpha\mathbf p)\|_2=|\alpha|\|\mathbf D_m(\Theta)\mathbf p\|_2$. Consequently, $\widetilde g_r(\alpha\mathbf p;\Theta)=|\alpha|\widetilde g_r(\mathbf p;\Theta)$, which establishes absolute homogeneity.

For any $\mathbf p,\mathbf q\in\mathbb R^L$, the componentwise inequality $|\mathbf p+\mathbf q|\leq|\mathbf p|+|\mathbf q|$ and $\mathbf a_m(\Theta)\geq\mathbf0$ imply:
\begin{equation}
\mathbf a_m^\top(\Theta)|\mathbf p+\mathbf q|
\leq
\mathbf a_m^\top(\Theta)|\mathbf p|
+
\mathbf a_m^\top(\Theta)|\mathbf q|.
\end{equation}
Moreover,
\begin{equation}
\|\mathbf D_m(\Theta)(\mathbf p+\mathbf q)\|_2
\leq
\|\mathbf D_m(\Theta)\mathbf p\|_2
+
\|\mathbf D_m(\Theta)\mathbf q\|_2.
\end{equation}
Together with $|p_l+q_l|\leq|p_l|+|q_l|$, these inequalities establish the subadditivity of each normalized component. By componentwise monotonicity of the outer $\ell_r$ norm on the nonnegative orthant and Minkowski's inequality~\cite{rudin1974real}, we obtain:
\begin{equation}
\widetilde g_r(\mathbf p+\mathbf q;\Theta)
\leq
\widetilde g_r(\mathbf p;\Theta)
+
\widetilde g_r(\mathbf q;\Theta).
\end{equation}
Thus, $\widetilde g_r(\cdot;\Theta)$ satisfies the triangle inequality and is a norm on $\mathbb R^L$.

To establish monotonicity, consider any $\mathbf p,\mathbf q\in\mathbb R^L$ satisfying $|\mathbf p|\leq|\mathbf q|$ componentwise. Since $\mathbf a_m(\Theta)\geq\mathbf0$ and $\mathbf D_m(\Theta)$ is nonnegative diagonal, we have:
\begin{align}
\mathbf a_m^\top(\Theta)|\mathbf p|
&\leq
\mathbf a_m^\top(\Theta)|\mathbf q|,\\
\|\mathbf D_m(\Theta)\mathbf p\|_2
&\leq
\|\mathbf D_m(\Theta)\mathbf q\|_2.
\end{align}
The normalized box terms satisfy the same ordering. Consequently, $\widetilde g_r(\mathbf p;\Theta)\leq\widetilde g_r(\mathbf q;\Theta)$, establishing monotonicity. Finally, since $|\mathbf p|=\mathbf p$ for $\mathbf p\geq\mathbf0$, we have $\widetilde g_r(\mathbf p;\Theta)=g_r(\mathbf p;\Theta)$.
\end{proof}

\begin{algorithm}[t]
\caption{CartoPower Framework}
\label{alg:cartopower}
\begin{algorithmic}[1]
\STATE \textbf{Input:}
training data $\mathcal D$, initial parameters $\psi^0$,
learning rates $\{\alpha_h\}$, and tolerances
$\varepsilon_{\mathrm{out}},\varepsilon_{\mathrm{up}}$.

\FOR{$h=0,1,2,\ldots$}
    \STATE Generate
    $\Theta^h=\Theta_{\psi^h}(\mathcal D)$ and construct
    $\mathcal P_r(\Theta^h)$;
    \STATE Initialize $\boldsymbol\eta^0=\mathbf1$;

    \FOR{$k=0,1,2,\ldots$}
        \STATE Solve the fixed-point problem
        \eqref{eq:conditional_iteration} for $\mathbf p^k$;
        \STATE Compute $\mathbf s^k$, the boundary normal
        $\mathbf n^k$, and the tangent ascent direction
        $\mathbf d^k$ using
        \eqref{eq:boundary_normal}--\eqref{eq:tangent_direction};

        \IF{$\|\mathbf d^k\|_2\leq\varepsilon_{\mathrm{out}}$}
            \STATE Set $\mathbf p^{\star,h}=\mathbf p^k$ and
            \textbf{break};
        \ENDIF

        \STATE Update $\boldsymbol\eta^{k+1}$ by the step \eqref{eq:trial_eta}--\eqref{eq:armijo};
    \ENDFOR

    \STATE Evaluate $\mathcal L(\mathbf p^{\star,h})$ and compute $\nabla_{\Theta^h}\mathcal L$ from
    \eqref{eq:hypergradient_adjoint_system}--%
    \eqref{eq:psi_hypergradient};
    \STATE Update $\psi^{h+1}=\Pi_{\Psi}\left(\psi^h-\alpha_h\nabla_{\psi^h}\mathcal L\right)$;

    \IF{$\|\psi^{h+1}-\psi^h\|_2\leq\varepsilon_{\mathrm{up}}$}
        \STATE Set $\psi^\star=\psi^{h+1}$ and \textbf{break};
    \ENDIF
\ENDFOR

\STATE Generate $\Theta_{\psi^\star}(\mathcal D)$ and compute $\mathbf p^\star(\Theta_{\psi^\star})$ using the same lower-level solver;

\STATE \textbf{Return:} $\psi^\star$, $\Theta_{\psi^\star}$, and $\mathbf p^\star(\Theta_{\psi^\star})$.
\end{algorithmic}
\end{algorithm}

\subsection{Normalized Fixed-Point Solver}
\label{subsec:conditional_fp}
Let $\boldsymbol\eta>\mathbf0$ denote a prescribed SINR ratio vector, which specifies the relative SINR levels among the links, and define:
\begin{equation}
\mathcal T_{\boldsymbol\eta}(\mathbf p)
=
\operatorname{diag}(\boldsymbol\eta)
(\mathbf F\mathbf p+\mathbf v).
\label{eq:cartopower_mapping}
\end{equation}
We consider the max--min problem:
\begin{equation}
\max_{\mathbf p\in\mathcal P_r(\Theta)}
\min_{1\leq l\leq L}
\frac{\gamma_l(\mathbf p)}{\eta_l},
\label{prob:conditional_maxmin}
\end{equation}
which finds the largest common SINR scaling factor consistent with the prescribed relative SINR levels.

\begin{theorem}
\label{thm:conditional_fp}
Under Assumption~\ref{as:cartopower}, for every fixed $\boldsymbol\eta>\mathbf0$, the conditional eigenvalue problem:
\begin{equation}
\mathcal T_{\boldsymbol\eta}(\mathbf p)
=
\lambda\mathbf p,
\qquad
g_r(\mathbf p;\Theta)=1,
\qquad
\mathbf p>\mathbf0,
\label{eq:conditional_eigenproblem}
\end{equation}
admits a unique solution $(\lambda_{\boldsymbol\eta}^\star,\mathbf p_{\boldsymbol\eta}^\star)$. Moreover, for every $\mathbf p^{(0)}>\mathbf0$, the normalized iteration:
\begin{equation}
\mathbf p^{(t+1)}
=
\frac{
\mathcal T_{\boldsymbol\eta}(\mathbf p^{(t)})
}{
g_r\!\left(
\mathcal T_{\boldsymbol\eta}(\mathbf p^{(t)});\Theta
\right)
}
\label{eq:conditional_iteration}
\end{equation}
converges to $\mathbf p_{\boldsymbol\eta}^\star$. This vector is the unique optimal solution of \eqref{prob:conditional_maxmin}, whose optimal value is $t_{\boldsymbol\eta}^\star =1/\lambda_{\boldsymbol\eta}^\star$. Furthermore, $\gamma_l(\mathbf p_{\boldsymbol\eta}^\star)=t_{\boldsymbol\eta}^\star\eta_l$ for all $l=1,\ldots,L$.
\end{theorem}

\begin{proof}
For every $\mathbf p\geq\mathbf0$, $\mathcal T_{\boldsymbol\eta}(\mathbf p)=\operatorname{diag}(\boldsymbol\eta)(\mathbf F\mathbf p+\mathbf v)>\mathbf0$, so positivity holds. If $\mathbf0\leq\mathbf p\leq\mathbf q$, then $\mathbf F(\mathbf q-\mathbf p)\geq\mathbf0$, which gives $\mathcal T_{\boldsymbol\eta}(\mathbf p)\leq\mathcal T_{\boldsymbol\eta}(\mathbf q)$. Thus, the mapping is componentwise monotone. Finally, for every $\alpha>1$:
\begin{align}
\alpha\mathcal T_{\boldsymbol\eta}(\mathbf p)
-
\mathcal T_{\boldsymbol\eta}(\alpha\mathbf p)
&=
(\alpha-1)
\operatorname{diag}(\boldsymbol\eta)\mathbf v
>
\mathbf0.
\label{eq:cartopower_scalability}
\end{align}
Hence, $\mathcal T_{\boldsymbol\eta}(\alpha\mathbf p)<\alpha\mathcal T_{\boldsymbol\eta}(\mathbf p)$, establishing scalability. Therefore, $\mathcal T_{\boldsymbol\eta}$ is a continuous standard interference mapping \cite{yates1995framework}.

By Lemma~\ref{lem:gr_monotone_norm}, $g_r(\cdot;\Theta)$ is the restriction of a monotone norm to $\mathbb R_+^L$. The normalized conditional eigenvalue theorem \cite{tan2015wireless} therefore establishes the existence and uniqueness of $(\lambda_{\boldsymbol\eta}^\star,\mathbf p_{\boldsymbol\eta}^\star)$ and convergence of \eqref{eq:conditional_iteration}. To establish max--min optimality, note that:
\begin{equation}
\frac{\gamma_l(\mathbf p)}{\eta_l}
=
\frac{p_l}
{\eta_l\bigl((\mathbf F\mathbf p)_l+v_l\bigr)}
=
\frac{p_l}
{\bigl(\mathcal T_{\boldsymbol\eta}(\mathbf p)\bigr)_l}.
\label{eq:normalized_sinr_ratio}
\end{equation}
At the conditional eigenvector,
\begin{equation}
\frac{\gamma_l(\mathbf p_{\boldsymbol\eta}^\star)}
{\eta_l}
=
\frac{p_{\boldsymbol\eta,l}^\star}
{\lambda_{\boldsymbol\eta}^\star
p_{\boldsymbol\eta,l}^\star}
=
\frac{1}{\lambda_{\boldsymbol\eta}^\star}
\end{equation}
for all $l$. Additionally, for any feasible $\mathbf q\in\mathcal P_r(\Theta)$, define:
\begin{equation}
c=
\min_{1\leq l\leq L}
\frac{q_l}{p_{\boldsymbol\eta,l}^\star},
\qquad
i\in\arg\min_{1\leq l\leq L}
\frac{q_l}{p_{\boldsymbol\eta,l}^\star}.
\end{equation}
Since $\mathbf q\geq c\mathbf p_{\boldsymbol\eta}^\star$, monotonicity and positive homogeneity of $g_r$ imply:
\begin{equation}
1
\geq g_r(\mathbf q;\Theta)
\geq c\,g_r(\mathbf p_{\boldsymbol\eta}^\star;\Theta)
=c.
\end{equation}
Using monotonicity and the affine structure of $\mathcal T_{\boldsymbol\eta}$, we obtain:
\begin{align}
\mathcal T_{\boldsymbol\eta}(\mathbf q)
\geq
\mathcal T_{\boldsymbol\eta}
(c\mathbf p_{\boldsymbol\eta}^\star)
=
c\lambda_{\boldsymbol\eta}^\star
\mathbf p_{\boldsymbol\eta}^\star
+
(1-c)\operatorname{diag}(\boldsymbol\eta)\mathbf v.
\label{eq:conditional_comparison}
\end{align}
Since $q_i=cp_{\boldsymbol\eta,i}^\star$, it follows that:
\begin{equation}
\begin{aligned}
\min_l\frac{\gamma_l(\mathbf q)}{\eta_l}
\leq
\frac{q_i}
{\bigl(\mathcal T_{\boldsymbol\eta}(\mathbf q)\bigr)_i}
\leq
\frac{cp_{\boldsymbol\eta,i}^\star}
{c\lambda_{\boldsymbol\eta}^\star
p_{\boldsymbol\eta,i}^\star
+(1-c)\eta_i v_i}
\leq
\frac{1}{\lambda_{\boldsymbol\eta}^\star}.
\end{aligned}
\end{equation}
Thus, $\mathbf p_{\boldsymbol\eta}^\star$ attains the optimal value $t_{\boldsymbol\eta}^\star=1/\lambda_{\boldsymbol\eta}^\star$.

The last inequality is strict whenever $c<1$ because $\eta_i v_i>0$. If $c=1$, then $\mathbf q\geq\mathbf p_{\boldsymbol\eta}^\star$. The normalized box terms make $g_r$ strictly increasing under a componentwise increase with at least one strict inequality. Hence, any $\mathbf q\neq\mathbf p_{\boldsymbol\eta}^\star$ with $\mathbf q\geq\mathbf p_{\boldsymbol\eta}^\star$ would satisfy $g_r(\mathbf q;\Theta)>g_r(\mathbf p_{\boldsymbol\eta}^\star;\Theta)=1$, contradicting feasibility. Therefore, $\mathbf p_{\boldsymbol\eta}^\star$ is the unique optimal solution.
\end{proof}

By construction, $g_r(\mathbf p^{(t)};\Theta)=1$ for all $t\geq1$. Hence, Lemma~\ref{lem:gauge_approx} guarantees $\mathbf p^{(t)}\in\mathcal P_{\mathrm{sp}}(\Theta)$. The normalized iteration therefore preserves feasibility after the first update and solves the conditional max--min problem without projection or an inner conic solver.

\subsection{WSR-Oriented SINR-Ratio Update}
\label{subsec:sinr_direction_update}
To improve the SINR ratio vector used by the fixed-point solver, introduce the log-SINR variable $\mathbf s=\log\boldsymbol\gamma$ with $\boldsymbol\gamma=e^{\mathbf s}$. For any $\mathbf s$ satisfying $\rho(\operatorname{diag}(e^{\mathbf s})\mathbf F)<1$, the unique corresponding power vector is:
\begin{equation}
\mathbf p(\mathbf s)
=
\left(
\mathbf I-\operatorname{diag}(e^{\mathbf s})\mathbf F
\right)^{-1}
\operatorname{diag}(e^{\mathbf s})\mathbf v.
\label{eq:sinr_power_map}
\end{equation}
Conversely, every $\mathbf p>\mathbf0$ induces a SINR vector satisfying $\operatorname{diag}(\boldsymbol\gamma)\mathbf F\mathbf p<\mathbf p$ since $\mathbf v>\mathbf0$, implying $\rho(\operatorname{diag}(\boldsymbol\gamma)\mathbf F)<1$. Thus, the positive-power and feasible log-SINR representations are one-to-one.

Define the log-SINR domain $\mathcal S=\left\{\mathbf s\in\mathbb R^L:\rho(\operatorname{diag}(e^{\mathbf s})\mathbf F)<1\right\}$. The boundary function and WSR in this domain are $G_r(\mathbf s;\Theta)=\log g_r\!\left(\mathbf p(\mathbf s);\Theta\right)$ and $\widehat U(\mathbf s)=\sum_{l=1}^{L}w_l\log(1+e^{s_l})$, respectively. Thus, the strictly positive feasible boundary is characterized by $G_r(\mathbf s;\Theta)=0$.

At $\mathbf p=\mathbf p(\mathbf s)$, let:
\begin{align}
\mathbf c_r
&=
\nabla_{\mathbf p}g_r(\mathbf p;\Theta) \notag \\
&=
g_r(\mathbf p;\Theta)^{1-r}
\sum_{j=1}^{J}
g_j(\mathbf p;\Theta)^{r-1}
\nabla_{\mathbf p}g_j(\mathbf p;\Theta).
\label{eq:smooth_gauge_gradient}
\end{align}
For a normalized spatial term:
\begin{equation}
\nabla_{\mathbf p}g_m(\mathbf p;\Theta)
=
\frac{1}{I_m}
\left[
\mathbf a_m(\Theta)
+
\beta
\frac{
\mathbf D_m(\Theta)^2\mathbf p
}{
\|\mathbf D_m(\Theta)\mathbf p\|_2
}
\right],
\label{eq:spatial_gradient}
\end{equation}
whenever $\mathbf D_m(\Theta)\mathbf p\neq\mathbf0$. If $\mathbf D_m(\Theta)=\mathbf0$, the corresponding gradient reduces to $\mathbf a_m(\Theta)/I_m$. The gradient of the normalized box term $p_l/\bar p_l$ is $\mathbf e_l/\bar p_l$. Define the vector:
\begin{align}
\mathbf q
=
\left(
\mathbf I-\mathbf F^\top
\operatorname{diag}(\boldsymbol\gamma)
\right)^{-1}
\mathbf c_r.
\label{eq:boundary_adjoint}
\end{align}

\begin{lemma}
\label{lem:boundary_normal}
Under Assumption~\ref{as:cartopower}, at any $\mathbf s\in\mathcal S$ satisfying $G_r(\mathbf s;\Theta)=0$,
\begin{equation}
\nabla_{\mathbf s}G_r(\mathbf s;\Theta)
=
\mathbf p\circ\mathbf q
\triangleq
\mathbf n(\mathbf s;\Theta),
\label{eq:boundary_normal}
\end{equation}
where $\circ$ denotes the Hadamard product. Moreover, $\mathbf n(\mathbf s;\Theta)>\mathbf0$, so the boundary is regular and $\mathbf n^\top\mathbf1>0$.
\end{lemma}

\begin{proof}
The SINR relation satisfies $\mathbf p=\operatorname{diag}(\boldsymbol\gamma) (\mathbf F\mathbf p+\mathbf v)$. Differentiation gives:
\begin{equation}
d\mathbf p
=
\operatorname{diag}(d\boldsymbol\gamma)
(\mathbf F\mathbf p+\mathbf v)
+
\operatorname{diag}(\boldsymbol\gamma)
\mathbf F\,d\mathbf p.
\end{equation}
Since $d\boldsymbol\gamma=\operatorname{diag}(\boldsymbol\gamma)d\mathbf s$ and $\operatorname{diag}(\boldsymbol\gamma)(\mathbf F\mathbf p+\mathbf v)=\mathbf p$, we obtain $\left(\mathbf I-\operatorname{diag}(\boldsymbol\gamma)\mathbf F\right)d\mathbf p=\operatorname{diag}(\mathbf p)d\mathbf s$. Hence:
\begin{equation}
d\mathbf p
=
\left(
\mathbf I-\operatorname{diag}(\boldsymbol\gamma)
\mathbf F
\right)^{-1}
\operatorname{diag}(\mathbf p)d\mathbf s.
\end{equation}

Since $g_r(\mathbf p;\Theta)=1$ on the boundary, applying the chain rule gives:
\begin{align}
dG_r
&=
\frac{1}{g_r(\mathbf p;\Theta)}
\nabla_{\mathbf p}g_r(\mathbf p;\Theta)^\top
d\mathbf p
=
\mathbf c_r^\top d\mathbf p
\notag\\
&=
\mathbf c_r^\top
\left(
\mathbf I-\operatorname{diag}(\boldsymbol\gamma)
\mathbf F
\right)^{-1}
\operatorname{diag}(\mathbf p)d\mathbf s.
\end{align}
By the definition of $\mathbf q$ in \eqref{eq:boundary_adjoint}, we obtain $dG_r=\mathbf q^\top\operatorname{diag}(\mathbf p)d\mathbf s=(\mathbf p\circ\mathbf q)^\top d\mathbf s$. Therefore, $\nabla_{\mathbf s}G_r(\mathbf s;\Theta)=\mathbf p\circ\mathbf q$.

Under Assumption~\ref{as:cartopower}, all normalized constraint gradients are nonnegative. Moreover, since $\mathbf p>\mathbf0$, the normalized box terms contribute strictly positive components to $\mathbf c_r$. Specifically, by \eqref{eq:smooth_gauge_gradient},
\begin{equation}
[\mathbf c_r]_l
\geq
g_r(\mathbf p;\Theta)^{1-r}
\left(\frac{p_l}{\bar p_l}\right)^{r-1}
\frac{1}{\bar p_l}
>0,
\end{equation}
for every $l$, establishing $\mathbf c_r>\mathbf0$.

Since $\rho(\mathbf F^\top\operatorname{diag}(\boldsymbol\gamma))=\rho(\operatorname{diag}(\boldsymbol\gamma)\mathbf F)<1$, the Neumann series yields:
\begin{equation}
\left(
\mathbf I-\mathbf F^\top
\operatorname{diag}(\boldsymbol\gamma)
\right)^{-1}
=
\sum_{k=0}^{\infty}
\left(
\mathbf F^\top
\operatorname{diag}(\boldsymbol\gamma)
\right)^k
\geq\mathbf I,
\end{equation}
where the inequality is componentwise. Consequently, $\mathbf q\geq\mathbf c_r>\mathbf0$. Since $\mathbf p>\mathbf0$, we obtain $\mathbf n=\mathbf p\circ\mathbf q>\mathbf0$, which establishes boundary regularity and $\mathbf n^\top\mathbf1>0$.
\end{proof}

The WSR gradient in the log-SINR domain is $m_l(\mathbf s)=w_le^{s_l}/(1+e^{s_l})$ and $\mathbf m(\mathbf s)=\nabla_{\mathbf s}\widehat U(\mathbf s)$. The vector $\mathbf m$ gives the locally steepest WSR-increase direction, but it is generally not tangent to the feasible boundary $G_r(\mathbf s;\Theta)=0$. Projecting $\mathbf m$ onto the tangent space of the feasible boundary gives:
\begin{equation}
\mathbf d
=
\mathbf m
-
\frac{\mathbf n^\top\mathbf m}{\|\mathbf n\|_2^2}
\mathbf n.
\label{eq:tangent_direction}
\end{equation}

By Lemma~\ref{lem:boundary_normal}, $\mathbf n\neq\mathbf0$, so the projection is well defined. Moreover, $\mathbf n^\top\mathbf d=0$ and $\mathbf m^\top\mathbf d=\|\mathbf d\|_2^2$. Hence, $\mathbf d$ is tangent to the boundary and is a strict WSR ascent direction whenever $\mathbf d\neq\mathbf0$. For a trial stepsize $\nu>0$, set:
\begin{equation}
\boldsymbol\eta_{\mathrm{trial}}
=
\exp(\mathbf s+\nu\mathbf d).
\label{eq:trial_eta}
\end{equation}

Because a finite tangent step may leave the boundary, the normalized fixed-point solver in Theorem~\ref{thm:conditional_fp} returns the largest common scaling factor $t_{\boldsymbol\eta_{\mathrm{trial}}}^\star$ such that $t_{\boldsymbol\eta_{\mathrm{trial}}}^\star\boldsymbol\eta_{\mathrm{trial}}$ is boundary feasible. Let $t^\star=t_{\boldsymbol\eta_{\mathrm{trial}}}^\star$ for the current trial. The corresponding radial retraction is:
\begin{align}
R_{\mathbf s}(\nu\mathbf d)
=
\mathbf s+\nu\mathbf d+\log(t^\star)\mathbf1,
\quad
G_r(R_{\mathbf s}(\nu\mathbf d);\Theta)=0.
\label{eq:radial_retraction}
\end{align}
This correction preserves the relative SINR levels specified by $\boldsymbol\eta_{\mathrm{trial}}$ while restoring boundary feasibility.

Starting from a positive initial trial stepsize $\nu_0$, the step is accepted when:
\begin{equation}
\widehat U(R_{\mathbf s}(\nu\mathbf d))
\geq
\widehat U(\mathbf s)
+
c_{\mathrm A}\nu\|\mathbf d\|_2^2,
\qquad
c_{\mathrm A}\in(0,1),
\label{eq:armijo}
\end{equation}
otherwise $\nu\leftarrow\rho_{\mathrm A}\nu$ with $\rho_{\mathrm A}\in(0,1)$.

\begin{theorem}
\label{thm:cartopower_convergence}
Under Assumption~\ref{as:cartopower}, suppose the log-SINR iterates remain in a compact boundary region $\mathcal K\subset\mathcal S$ where $\rho(\operatorname{diag}(e^{\mathbf s})\mathbf F)\leq\bar\rho<1$. Assume exact fixed-point corrections and gradient evaluations, with a fixed initial backtracking stepsize $\nu_0>0$. Then all power iterates satisfy the original robust constraints, the accepted WSR sequence is nondecreasing, and $\|\mathbf d^k\|_2\to0$ for any infinite iterate sequence. Moreover, every accumulation point $\mathbf s^\star$ satisfies:
\begin{equation}
\nabla_{\mathbf s}\widehat U(\mathbf s^\star)
=
\mu^\star
\nabla_{\mathbf s}G_r(\mathbf s^\star;\Theta),
\qquad
G_r(\mathbf s^\star;\Theta)=0,
\label{eq:log_sinr_stationarity}
\end{equation}
for some $\mu^\star>0$. Consequently, $\mathbf p(\mathbf s^\star)$ is stationary for \eqref{prob:smooth_wsr}.
\end{theorem}

\begin{proof}
By Theorem~\ref{thm:conditional_fp}, the normalized fixed-point correction returns each trial point to $g_r(\mathbf p;\Theta)=1$. Hence, Lemma~\ref{lem:gauge_approx} guarantees feasibility with respect to the original robust constraints.
For $\mathbf s\in\mathcal K$ and a sufficiently small perturbation $\mathbf z$, consider the scalar correction $\xi$ defined by:
\begin{equation}
G_r(\mathbf s+\mathbf z+\xi\mathbf1;\Theta)=0.
\label{eq:implicit_radial_correction}
\end{equation}
At $(\mathbf z,\xi)=(\mathbf0,0)$, the derivative with respect to $\xi$ is $\mathbf n^\top\mathbf1>0$ by Lemma~\ref{lem:boundary_normal}. The implicit function theorem therefore establishes a locally unique smooth correction $\xi=\xi_{\mathbf s}(\mathbf z)$ with $\xi_{\mathbf s}(\mathbf0)=0$, coinciding with the fixed-point correction by Theorem~\ref{thm:conditional_fp}.

Differentiating \eqref{eq:implicit_radial_correction} gives $\nabla_{\mathbf z}\xi_{\mathbf s}(\mathbf0)=-\mathbf n/(\mathbf n^\top\mathbf1)$. Since $\mathbf n^\top\mathbf d=0$, $\frac{\mathrm d}{\mathrm d\nu}\xi_{\mathbf s}(\nu\mathbf d)|_{\nu=0}=0$. Consequently,
\begin{equation}
\left.
\frac{\mathrm dR_{\mathbf s}(\nu\mathbf d)}
{\mathrm d\nu}
\right|_{\nu=0}
=
\mathbf d,
\quad
\left.
\frac{\mathrm d\widehat U(R_{\mathbf s}(\nu\mathbf d))}
{\mathrm d\nu}
\right|_{\nu=0}
=
\mathbf m^\top\mathbf d
=
\|\mathbf d\|_2^2.
\end{equation}

By compactness of $\mathcal K$, smoothness, and $\mathbf n^\top\mathbf1>0$, the local corrections admit uniformly bounded second derivatives in a sufficiently small neighborhood of $\mathcal K$. A second-order Taylor expansion yields:
\begin{equation}
\widehat U(R_{\mathbf s}(\nu\mathbf d))
\geq
\widehat U(\mathbf s)
+
\nu\|\mathbf d\|_2^2
-
C\nu^2\|\mathbf d\|_2^2,
\label{eq:retraction_ascent_bound}
\end{equation}
for sufficiently small $\nu\|\mathbf d\|_2$, where $C>0$ is independent of $\mathbf s\in\mathcal K$. Since $\mathbf d$ is bounded on $\mathcal K$, there exists a uniform $\bar\nu>0$ such that \eqref{eq:armijo} holds for every $0<\nu\leq\bar\nu$. Hence, backtracking terminates at each nonstationary iterate, with accepted stepsizes satisfying:
\begin{equation}
\nu_k\geq
\underline\nu
\coloneqq
\min\{\nu_0,\rho_{\mathrm A}\bar\nu\}>0.
\label{eq:uniform_stepsize_bound}
\end{equation}
By the Armijo condition,
\begin{equation}
\widehat U(\mathbf s^{k+1})
-
\widehat U(\mathbf s^k)
\geq
c_{\mathrm A}\underline\nu\|\mathbf d^k\|_2^2.
\label{eq:iteration_utility_increase}
\end{equation}
Thus, the WSR sequence is nondecreasing. Since $\widehat U$ is bounded above on $\mathcal K$, summing \eqref{eq:iteration_utility_increase} gives:
\begin{equation}
\sum_{k=0}^{\infty}\|\mathbf d^k\|_2^2
\leq
\frac{
\sup_{\mathbf s\in\mathcal K}\widehat U(\mathbf s)
-\widehat U(\mathbf s^0)
}{
c_{\mathrm A}\underline\nu
}
<\infty,
\end{equation}
which implies $\|\mathbf d^k\|_2\to0$.

For any accumulation point $\mathbf s^\star$, continuity gives $\mathbf d(\mathbf s^\star)=\mathbf0$. Substituting into \eqref{eq:tangent_direction} yields \eqref{eq:log_sinr_stationarity}, with:
\begin{equation}
\mu^\star
=
\frac{
\mathbf n(\mathbf s^\star;\Theta)^\top
\mathbf m(\mathbf s^\star)
}{
\|\mathbf n(\mathbf s^\star;\Theta)\|_2^2
}
>0,
\end{equation}
since both $\mathbf m$ and $\mathbf n$ are strictly positive.

Finally, the power mapping has the nonsingular Jacobian:
\begin{equation}
\frac{\partial\mathbf p}{\partial\mathbf s}
=
\left(
\mathbf I-\operatorname{diag}(\boldsymbol\gamma)\mathbf F
\right)^{-1}
\operatorname{diag}(\mathbf p).
\end{equation}
By the chain rule and $g_r(\mathbf p^\star;\Theta)=1$, \eqref{eq:log_sinr_stationarity} is equivalent to:
\begin{equation}
\nabla_{\mathbf p}U(\mathbf p^\star)
=
\mu^\star\nabla_{\mathbf p}g_r(\mathbf p^\star;\Theta),
\qquad
g_r(\mathbf p^\star;\Theta)=1,
\end{equation}
where $\mathbf p^\star=\mathbf p(\mathbf s^\star)>\mathbf0$. Since $\mu^\star>0$, this establishes stationarity for \eqref{prob:smooth_wsr}. The same condition holds if the algorithm terminates at $\mathbf d=\mathbf0$.
\end{proof}

\subsection{Implicit Differentiation}
\label{subsec:cartopower_differentiation}
Rather than differentiating through the fixed-point and line-search iterations, we differentiate the final stationarity system. Define
$\mathcal H(\mathbf s,\mu,\Theta) =
\left[\begin{smallmatrix}
\nabla_{\mathbf s}\widehat U(\mathbf s)
-\mu\nabla_{\mathbf s}G_r(\mathbf s;\Theta)\\
G_r(\mathbf s;\Theta)
\end{smallmatrix}\right]$.
At a regular stationary point, $\mathcal H(\mathbf s^\star,\mu^\star,\Theta)=\mathbf0$, and the Jacobian with respect to $(\mathbf s,\mu)$ is:
\begin{equation}
\mathbf K
=
\begin{bmatrix}
\nabla_{\mathbf s}^2\widehat U(\mathbf s^\star)
-
\mu^\star\nabla_{\mathbf s}^2G_r(\mathbf s^\star;\Theta)
&
-\nabla_{\mathbf s}G_r(\mathbf s^\star;\Theta)
\\
\nabla_{\mathbf s}G_r(\mathbf s^\star;\Theta)^\top
&
0
\end{bmatrix}.
\label{eq:kkt_jacobian}
\end{equation}

\begin{theorem}
\label{thm:implicit_gradient}
If $\mathcal H$ is continuously differentiable near $(\mathbf s^\star,\mu^\star,\Theta)$ and $\mathbf K$ is nonsingular, the stationary branch through $(\mathbf s^\star,\mu^\star)$ is locally differentiable in $\Theta$, with $\left[\begin{smallmatrix}
\partial\mathbf s^\star/\partial\Theta\\
\partial\mu^\star/\partial\Theta
\end{smallmatrix}\right]
=-\mathbf K^{-1}\frac{\partial\mathcal H}{\partial\Theta}$.
Moreover:
\begin{equation}
\mathbf J_{p,s}
\triangleq
\frac{\partial\mathbf p^\star}{\partial\mathbf s^\star}
=
\left(
\mathbf I-
\operatorname{diag}(\boldsymbol\gamma^\star)\mathbf F
\right)^{-1}
\operatorname{diag}(\mathbf p^\star).
\label{eq:power_sensitivity_s}
\end{equation}
\end{theorem}

\begin{proof}
The first result follows from the implicit function theorem applied to $\mathcal H(\mathbf s^\star,\mu^\star,\Theta)=\mathbf0$. Equation~\eqref{eq:power_sensitivity_s} follows by differentiating the SINR fixed-point relation.
\end{proof}

To avoid forming the full sensitivity Jacobian, solve:
\begin{equation}
\mathbf K^\top
\begin{bmatrix}
\boldsymbol\xi\\
\xi_\mu
\end{bmatrix}
=
\begin{bmatrix}
\mathbf J_{p,s}^\top
\nabla_{\mathbf p^\star}\mathcal L\\
0
\end{bmatrix}.
\label{eq:hypergradient_adjoint_system}
\end{equation}
The resulting hypergradients are:
\begin{align}
\nabla_\Theta\mathcal L =
- \left(\frac{\partial\mathcal H}{\partial\Theta}\right)^\top
\begin{bmatrix}
\boldsymbol\xi\\
\xi_\mu
\end{bmatrix},
\;\;
\nabla_\psi\mathcal L
=
\left(
\frac{\partial\Theta_\psi}{\partial\psi}
\right)^\top
\nabla_\Theta\mathcal L.
\label{eq:psi_hypergradient}
\end{align}

\section{Numerical Experiments}
\label{sec:experiments}

\subsection{Experimental Setup}
\label{subsec:experimental_setup}
We generate synthetic propagation fields over $[0,1]^2$ with $L$ optimized links and $M$ protected locations. For each random seed, the propagation scene, observation locations, and noise realizations are shared across grid resolutions to isolate spatial-discretization effects. Approximately $27.8\%$ of spatial points are observed. After fitting to sparse measurements, CartoPower refines the scene-specific cartography via decision-focused updates, projecting the nominal and uncertainty parameters onto $\Psi_{\mathrm{data}}$ and $\Psi_\delta$, respectively.
We parameterize
$\widehat h_l(x)=\exp(h_l^{\mathrm{base}}(x)+\boldsymbol\phi(x)^\top\psi_h^{(l)})$
and $\delta_l(x)=\delta_l^{\mathrm{base}}(x)
\exp(0.35\,\boldsymbol\phi(x)^\top\psi_\delta^{(l)})$,
with $\boldsymbol\phi(x)=[1,x_1-\tfrac12,x_2-\tfrac12,(x_1-\tfrac12)(x_2-\tfrac12)]^\top$ and a log-domain $\mathcal E_{\mathrm{SC}}$. By default, $L=8$, $M=225$, $r=32$, and $\beta=1$. The upper level runs for $18$ iterations, with each lower-level problem solved in double precision using tolerance $\varepsilon_{\mathrm{low}}=10^{-7}$ and a limit of $800$ iterations. The upper-level loss is
$\mathcal L_{\mathrm{up}}=-U(\mathbf p^\star)
+\rho_{\mathrm{up}}\mathcal V_{\mathrm{sp}}^{\mathrm{eval}}(\mathbf p^\star)$,
with $\rho_{\mathrm{up}}=400$ and
$\mathcal V_{\mathrm{sp}}^{\mathrm{eval}}$ defined in \eqref{eq:eval_violation}.

\textit{Baselines.}
We compare CartoPower with Map-Solve, a conventional predict-then-optimize baseline~\cite{elmachtoub2022smart}. Both share the same data-fitted initialization and lower-level solver, but Map-Solve freezes the cartography. We also use SciPy's Sequential Least Squares Programming (SLSQP) solver~\cite{virtanen2020scipy} with multiple initializations for the same smooth lower-level problem. Map-Solve assesses the benefit of decision-focused training, while SLSQP benchmarks lower-level solution quality.

\textit{Metrics.}
We report WSR, evaluation-field violation, gauge gap $\Delta_g=1-g_\infty(\mathbf p^\star)$, relative hypergradient error, KKT conditioning, effective active-constraint multiplicity, runtime, iteration count, and fixed-point and KKT residuals. End-to-end comparisons use five scenes (seeds $7$--$11$), reporting mean and median relative changes. The same reference field is used for upper-level training and evaluation within each scene. We further vary $r\in\{8,16,24,32,48\}$ at $(L,M)=(16,225)$, $M\in\{36,100,225,400,900\}$ at $(L,r)=(8,32)$, and $L\in\{4,8,16,32,64\}$ at $(M,r)=(100,32)$. Each configuration uses three scenes, reporting the median, 95th percentile, and maximum where appropriate.

\subsection{Experimental Results}

\subsubsection{End-to-End Decision Performance}
\label{subsubsec:end_to_end_performance}
\begin{figure}[t]
    \centering
    \subfloat[\scriptsize Objective.]{
        \includegraphics[width=0.32\columnwidth]{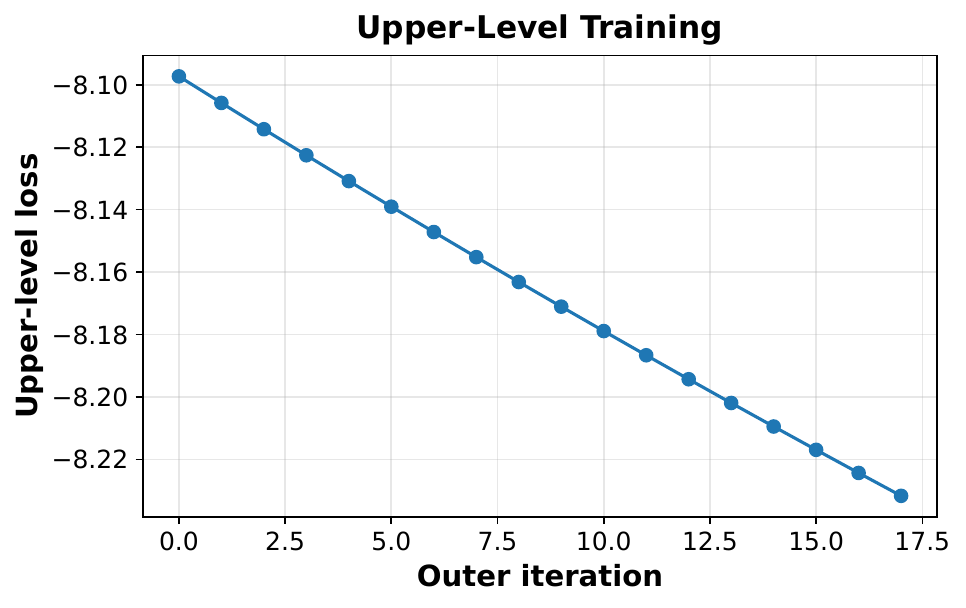}
        \label{fig:end_to_end_upper_loss}
    }
    \subfloat[\scriptsize WSR.]{
        \includegraphics[width=0.32\columnwidth]{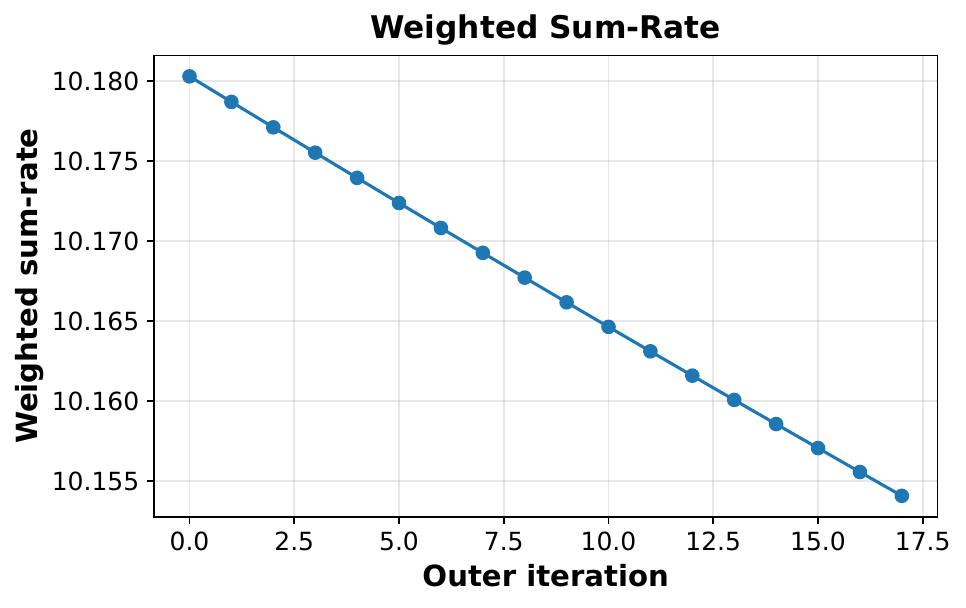}
        \label{fig:end_to_end_wsr}
    }
    \subfloat[\scriptsize Violation.]{
        \includegraphics[width=0.32\columnwidth]{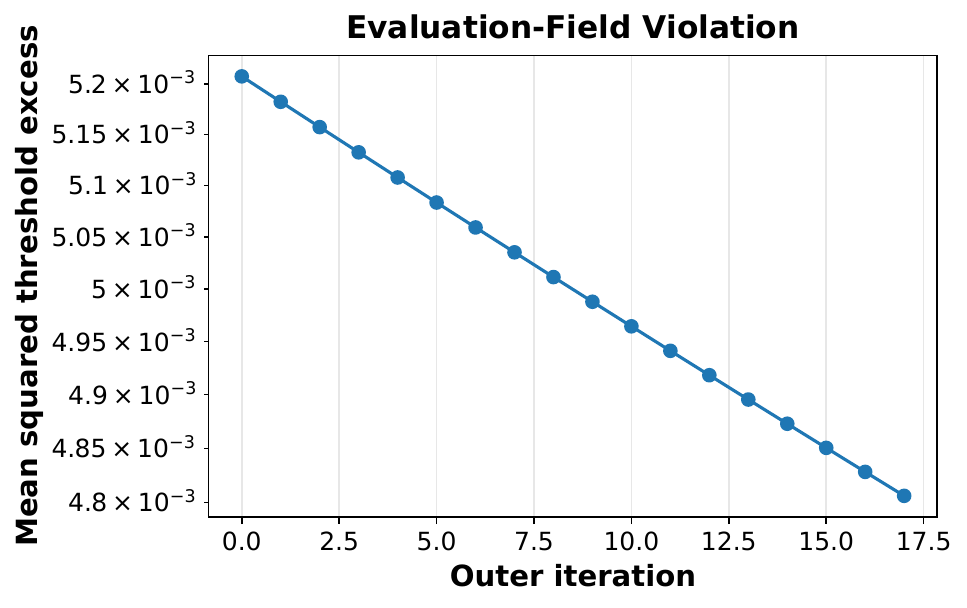}
        \label{fig:end_to_end_violation}
    }
    \caption{CartoPower training in a representative scene (seed $8$). The upper-level objective decreases from approximately $-8.10$ to $-8.23$, reducing the evaluation-field violation by $8.13\%$ ($5.21\times10^{-3}$ to $4.78\times10^{-3}$) with only a $0.27\%$ WSR loss ($10.180$ to $10.1526$).}
    \label{fig:end_to_end_training}
\end{figure}

\begin{figure}[t]
    \centering
    \subfloat[\scriptsize End-to-end performance.]{
        \includegraphics[width=0.485\columnwidth, trim={2mm 2mm 2mm 8mm}, clip]{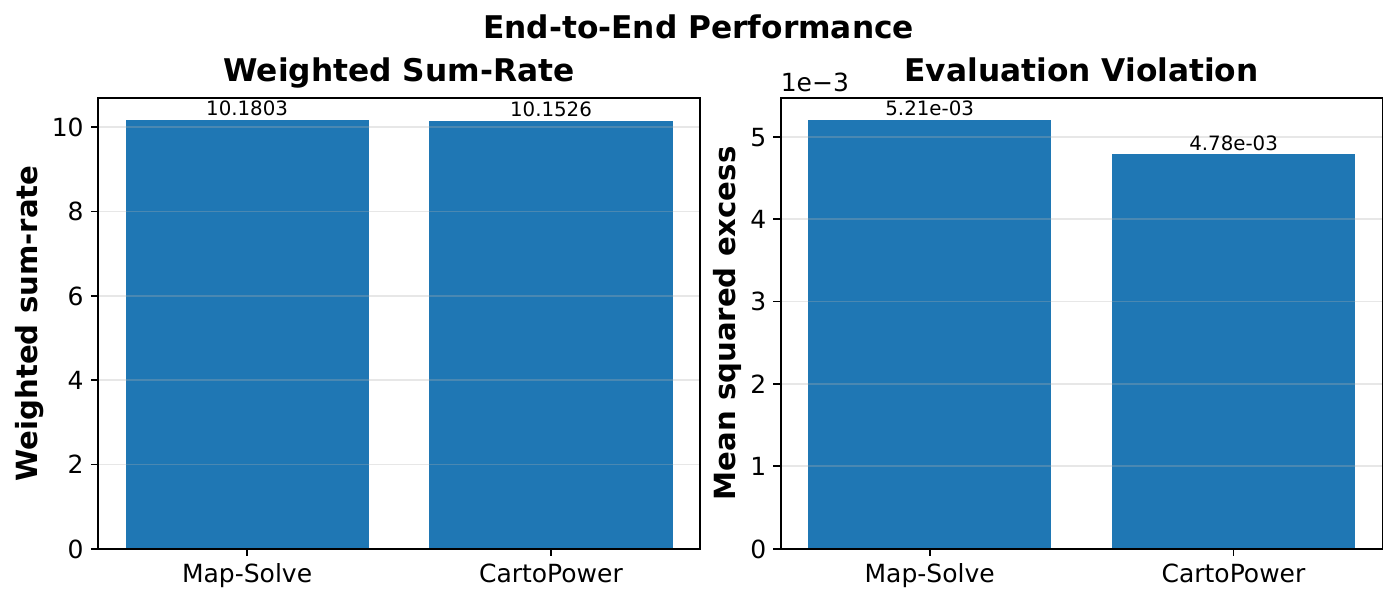}
        \label{fig:end_to_end_comparison}
    }
    \subfloat[\scriptsize Lower-solver comparison.]{
        \includegraphics[width=0.485\columnwidth, trim={2mm 2mm 2mm 8mm}, clip]{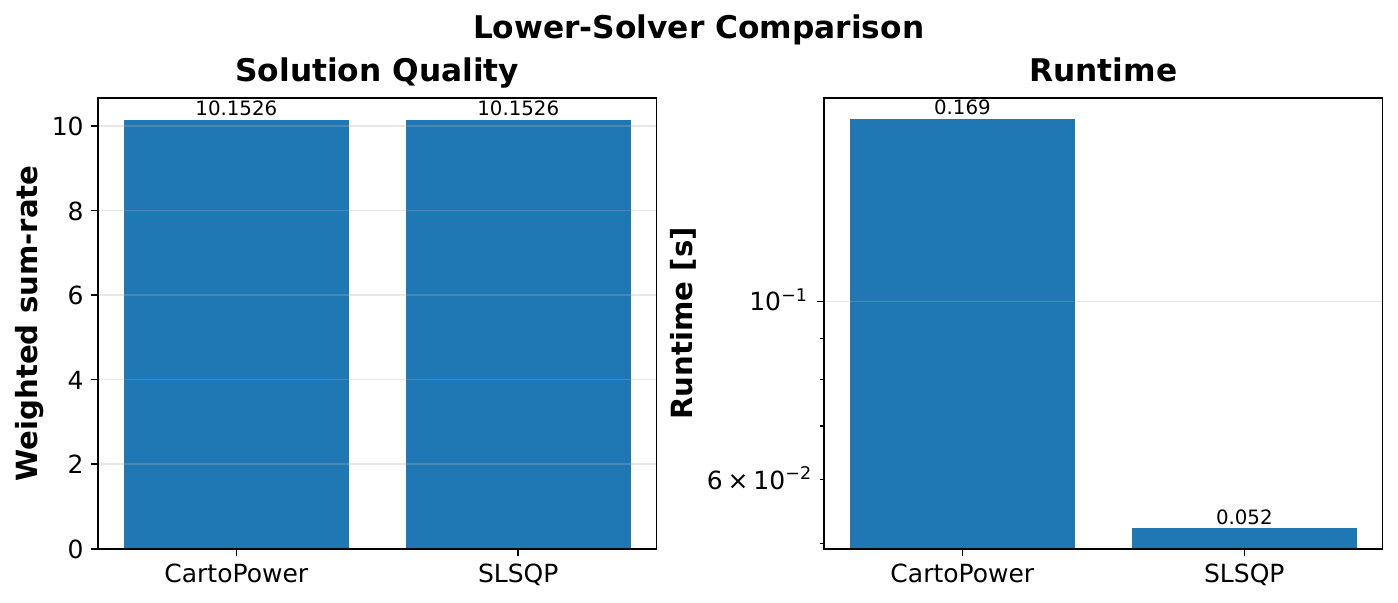}
        \label{fig:lower_solver_comparison}
    }
    \caption{Performance comparison in a representative scene (seed $8$).
    (a) CartoPower reduces evaluation-field violation by $8.13\%$ at a $0.27\%$ WSR loss relative to Map-Solve.
    (b) CartoPower and SLSQP achieve the same lower-level solution quality, with runtimes reported for reference only.}
    \label{fig:performance_solver_comparison}
\end{figure}

We compare CartoPower with Map-Solve over five independently generated wireless scenes. CartoPower reduces evaluation-field violations in four of five scenes, by $8.13\%$, $9.56\%$, $11.71\%$, and $4.80\%$; in the fifth, the Map-Solve violation is already an order of magnitude smaller and nearly non-binding, so CartoPower increases it slightly ($\approx 2.5\%$) while raising WSR. Overall this gives mean and median reductions of $6.35\%$ and $8.13\%$ at a $0.22\%$ average WSR loss. All lower-level solves converge, with maximum KKT residual and finite-difference hypergradient relative error below $8.25\times10^{-8}$ and $3.16\times10^{-4}$. For a representative scene (seed $8$), Fig.~\ref{fig:end_to_end_training} shows a monotonic decrease in the upper-level objective. The WSR decreases from $10.1803$ to $10.1526$, while the evaluation-field violation drops from $5.21\times10^{-3}$ to $4.78\times10^{-3}$, corresponding to a $0.27\%$ utility loss and an $8.13\%$ violation reduction. This tradeoff is summarized in Fig.~\ref{fig:performance_solver_comparison} (a). We also compare the CartoPower lower solver with multi-start SLSQP on the same final cartography and smooth-gauge feasible set. As shown in Fig.~\ref{fig:performance_solver_comparison} (b), both attain a WSR of $10.1526$ to four decimal places and satisfy $g_r(\mathbf p^\star)\approx1$. CartoPower takes $0.169$ s versus $0.052$ s for SLSQP, validating solution quality rather than runtime superiority. Its advantages lie in structured fixed-point updates, implicit differentiability, and stable large-scale behavior.

\begin{figure*}[t]
    \centering
    \includegraphics[width=0.98\textwidth, trim={3mm 3mm 3mm 12mm}, clip]{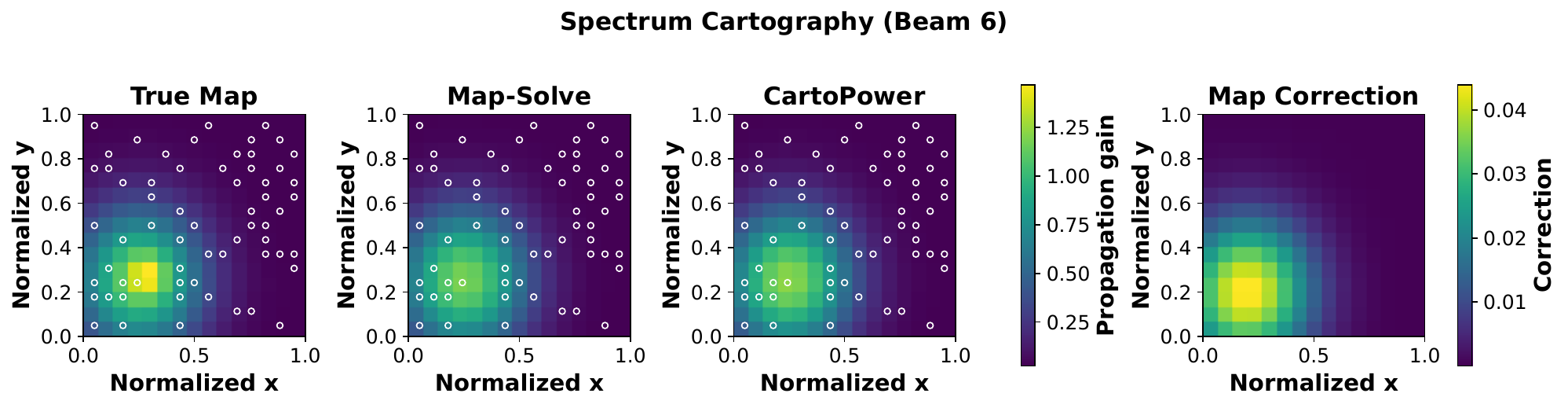}
    \caption{Decision-focused cartography update for beam~6. From left to right: reference map, Map-Solve estimate, CartoPower estimate, and CartoPower correction. White circles denote sparse observations. CartoPower increases the estimated gain mainly around the dominant high-gain region near $(x,y)\approx(0.25,0.25)$, with a maximum correction of approximately $4.5\times10^{-2}$, while leaving low-impact regions nearly unchanged.}
    \label{fig:cartography_evolution}
\end{figure*}

\begin{figure*}[t]
    \centering
    \includegraphics[width=0.98\textwidth, trim={3mm 3mm 3mm 12mm}, clip]{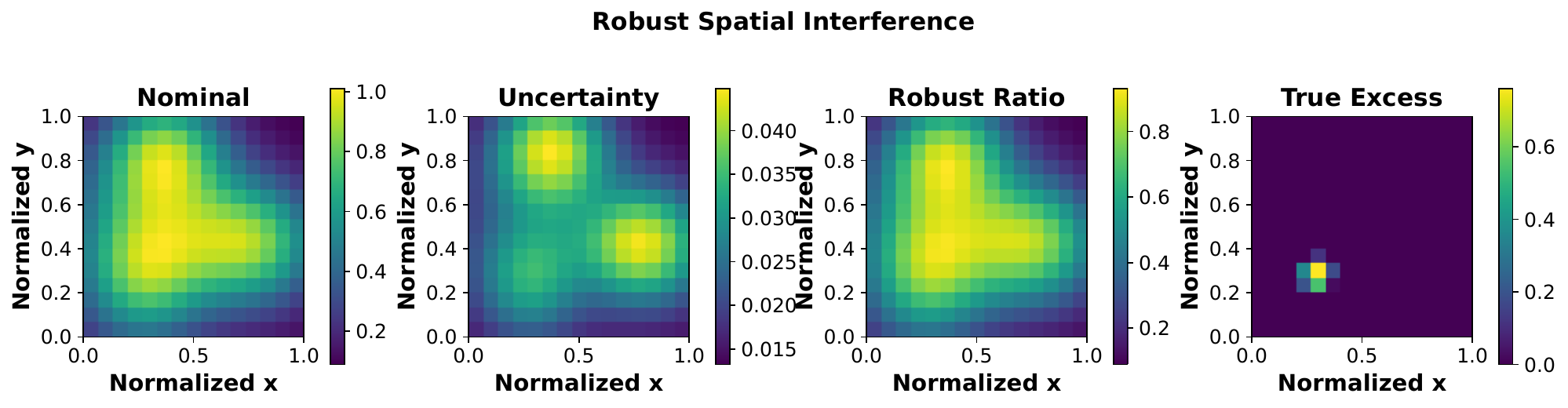}
    \caption{Robust spatial-interference decomposition under CartoPower: nominal interference, uncertainty margin, robust ratio, and reference-field excess. The uncertainty margin ranges from approximately $1.4\times10^{-2}$ to $4.3\times10^{-2}$, while the robust ratio remains below one throughout the learned model. The remaining reference-field excess is confined to a small region near $(x,y)\approx(0.3,0.3)$.}
    \label{fig:robust_spatial_interference}
\end{figure*}

\begin{figure}[t]
    \centering
    \includegraphics[width=0.96\columnwidth, trim={2mm 2mm 2mm 8mm}, clip]{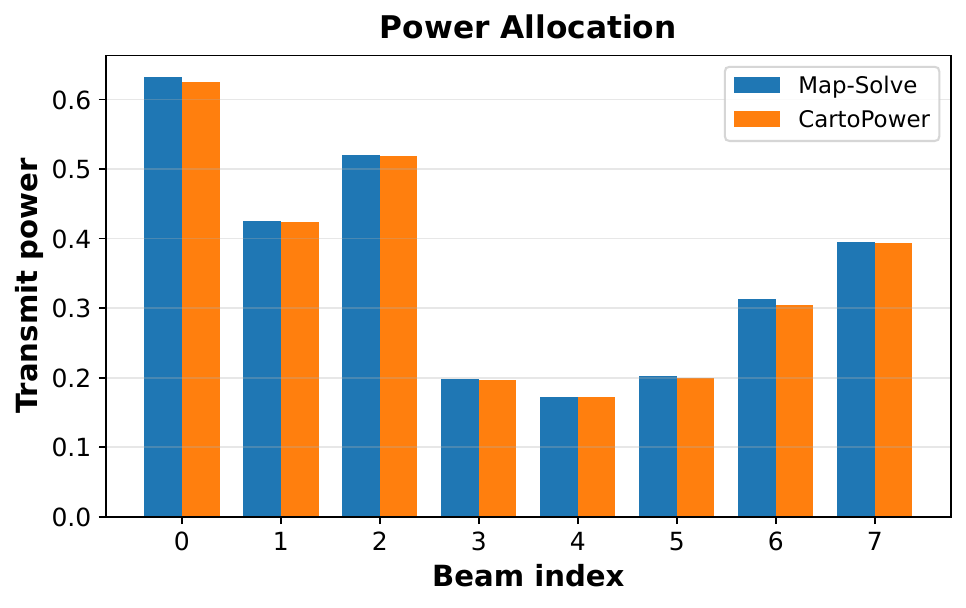}
    \caption{Power allocations of Map-Solve and CartoPower. CartoPower makes only minor beam-dependent reductions, with the largest absolute change below approximately $8\times10^{-3}$, while improving spatial protection.}
    \label{fig:power_allocation_comparison}
\end{figure}

\subsubsection{Decision-Focused Cartography Visualization}
\label{subsubsec:cartography_visualization}
Fig.~\ref{fig:cartography_evolution} illustrates how CartoPower modifies the Map-Solve cartography for beam~6. Rather than uniformly adjusting the reconstructed field, CartoPower applies a localized positive correction around the dominant high-gain region near $(x,y)\approx(0.25,0.25)$, peaking at approximately $4.5\times10^{-2}$ and rapidly decaying outside this region. This reflects the decision-focused objective: map parameters are refined according to their influence on downstream robust power allocation while maintaining measurement consistency. Fig.~\ref{fig:robust_spatial_interference} further illustrates the resulting protection mechanism. The nominal interference and uncertainty margin jointly determine the robust ratio, which remains below one across the protection grid, satisfying the modeled constraints. The uncertainty margin varies spatially from approximately $1.4\times10^{-2}$ to $4.3\times10^{-2}$, while a small reference-field excess remains near $(x,y)\approx(0.3,0.3)$, revealing a localized discrepancy between the learned robust model and the reference field. As shown in Fig.~\ref{fig:power_allocation_comparison}, CartoPower slightly reduces the powers of beams~0 and~6 by approximately $7\times10^{-3}$ and $8\times10^{-3}$, respectively, while most other changes are on the order of $10^{-3}$. These results suggest that improved reference-field protection stems from coordinated cartography refinement and minor power adjustments rather than substantial changes in transmission policy.

\begin{figure*}[t]
    \centering
    \subfloat[\scriptsize Gauge gap.]{
        \includegraphics[width=0.24\textwidth, trim={2mm 2mm 2mm 2mm}, clip]
        {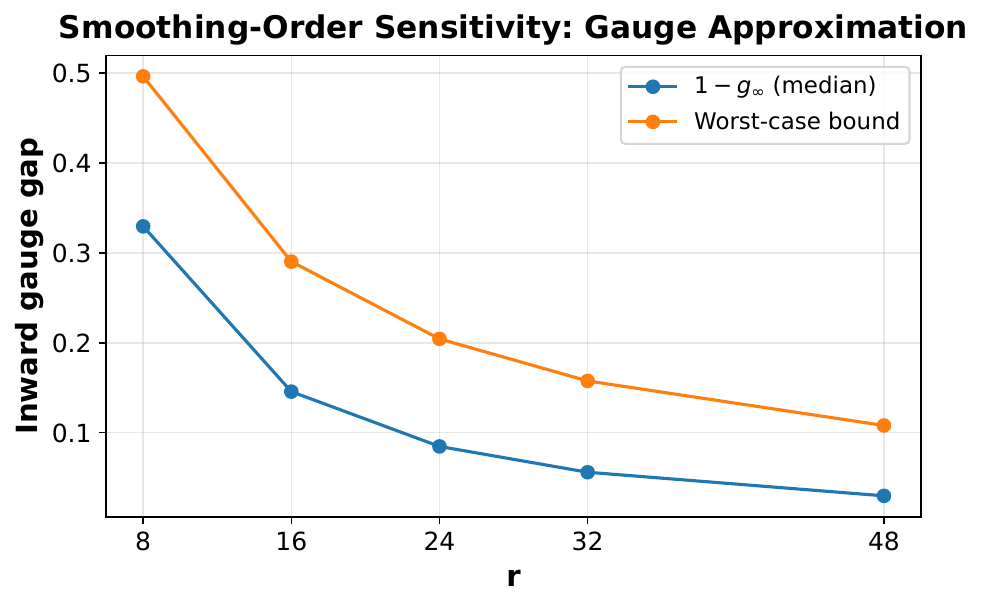}
        \label{fig:r_gap}
    }%\hfill
    \subfloat[\scriptsize KKT conditioning.]{
        \includegraphics[width=0.24\textwidth, trim={2mm 2mm 2mm 2mm}, clip]
        {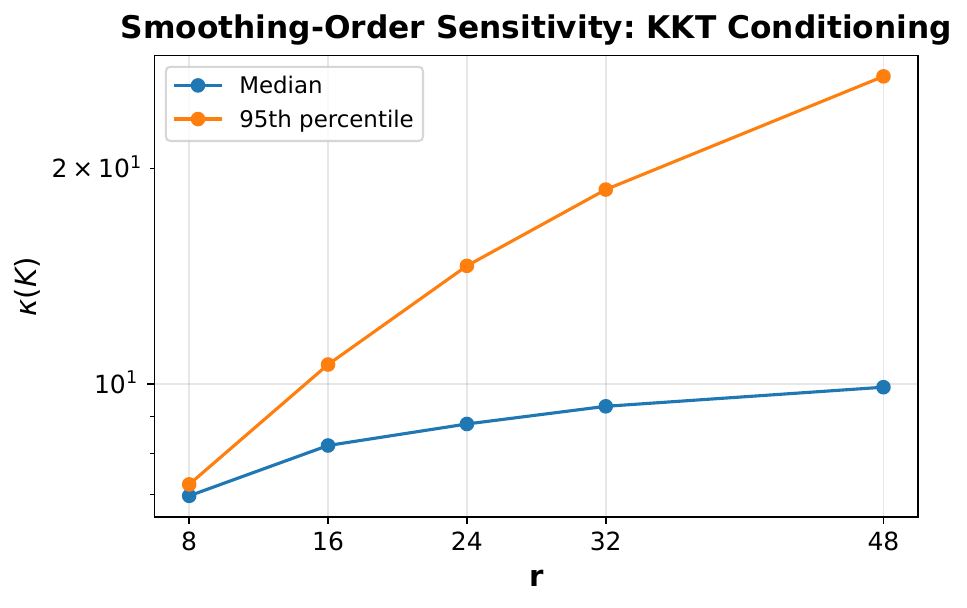}
        \label{fig:r_kappa}
    }
    \subfloat[\scriptsize Hypergradient error.]{
        \includegraphics[width=0.25\textwidth, trim={2mm 2mm 2mm 2mm}, clip]
        {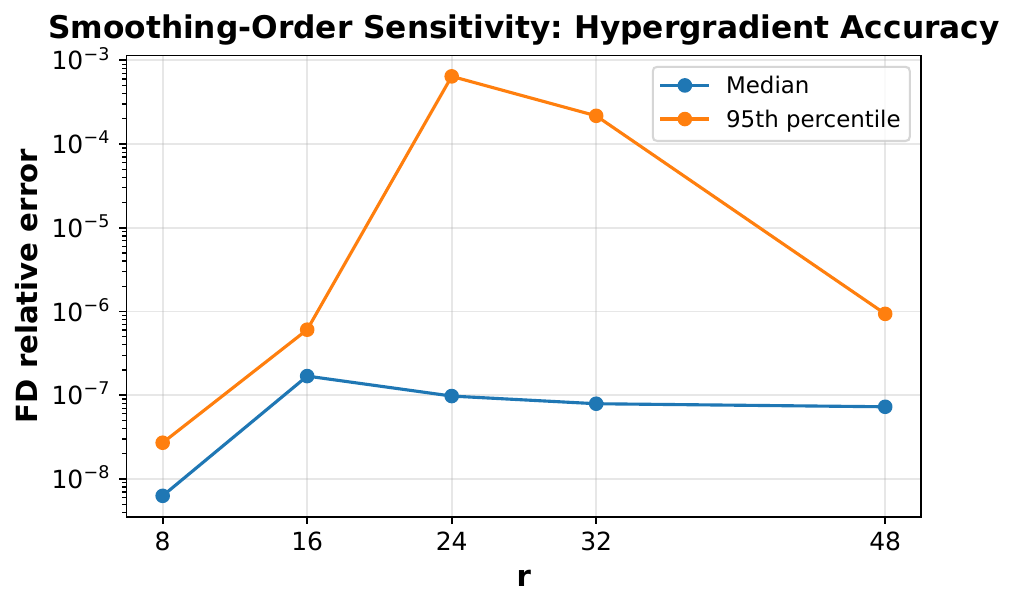}
        \label{fig:r_fd}
    }%\hfill
    \subfloat[\scriptsize Runtime.]{
        \includegraphics[width=0.225\textwidth, trim={2mm 2mm 2mm 2mm}, clip]
        {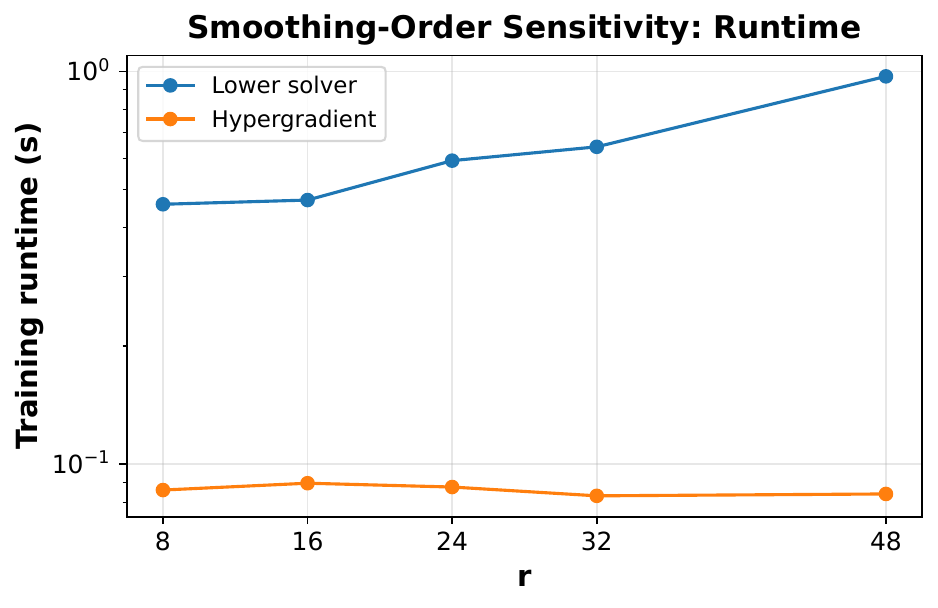}
        \label{fig:r_runtime}
    }
    \caption{Sensitivity to the smoothing order $r$. Increasing $r$ reduces the median inward gauge gap from $0.329$ to $0.030$, while increasing tail KKT conditioning and lower-solver cost. The 95th-percentile hypergradient error remains below $7\times10^{-4}$ across all tested orders, supporting the default choice $r=32$.}
    \label{fig:r_sensitivity}
\end{figure*}

\begin{figure*}[t]
    \centering
    \subfloat[\scriptsize Gauge gap.]{
        \includegraphics[width=0.24\textwidth, trim={2mm 2mm 2mm 2mm}, clip]
        {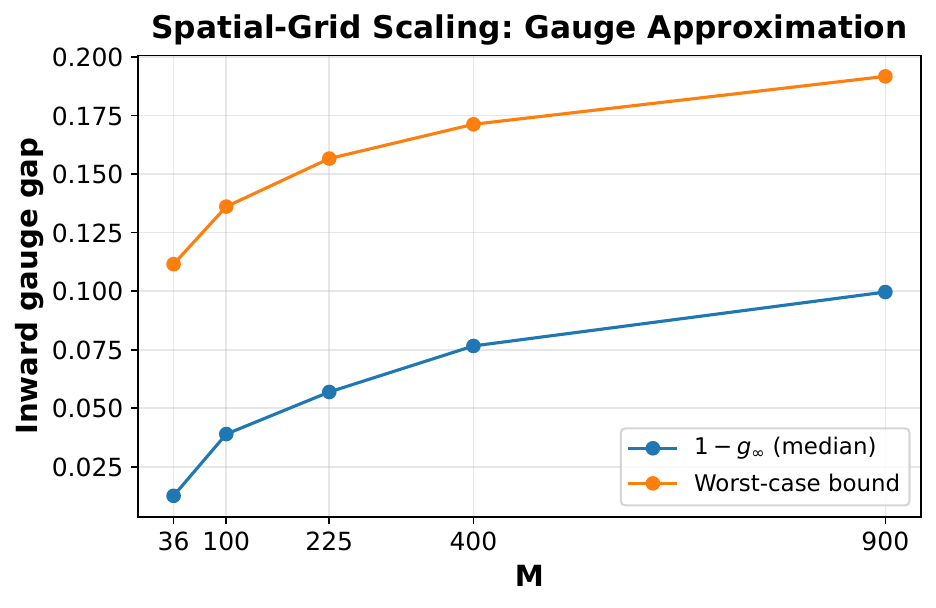}
        \label{fig:M_gap}
    }%\hfill
    \subfloat[\scriptsize KKT conditioning.]{
        \includegraphics[width=0.24\textwidth, trim={2mm 2mm 2mm 2mm}, clip]
        {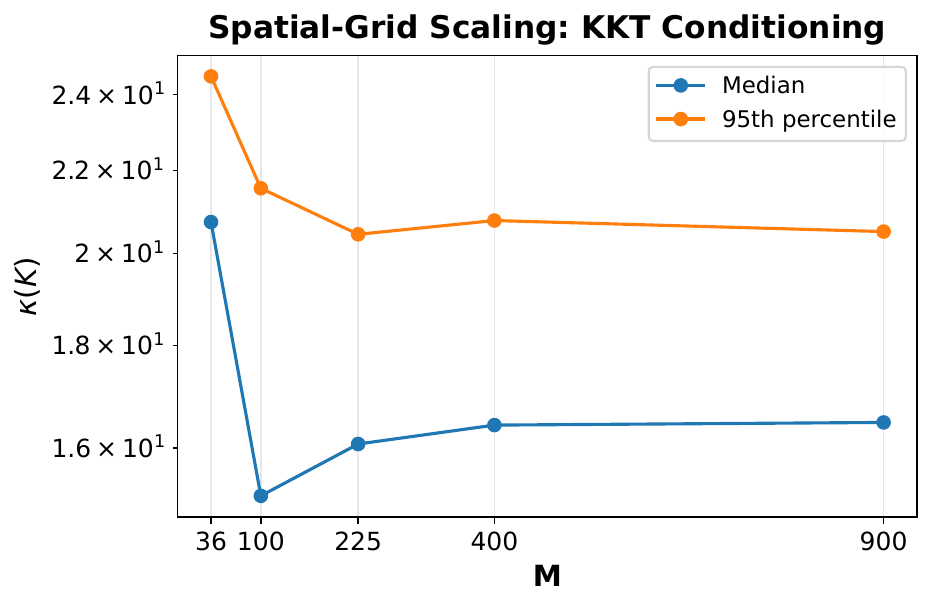}
        \label{fig:M_kappa}
    }
    \subfloat[\scriptsize Hypergradient error.]{
        \includegraphics[width=0.24\textwidth, trim={2mm 2mm 2mm 2mm}, clip]
        {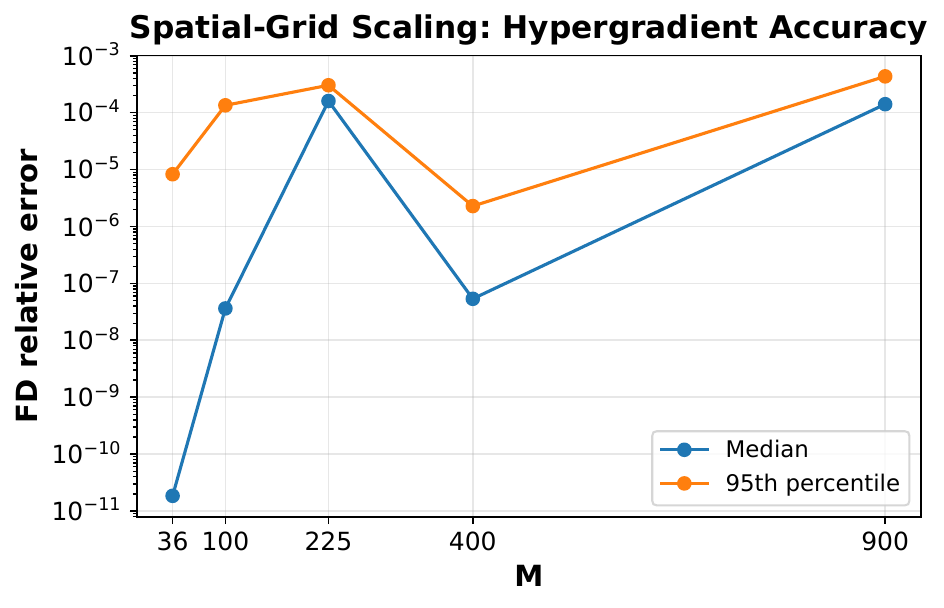}
        \label{fig:M_fd}
    }%\hfill
    \subfloat[\scriptsize Runtime.]{
        \includegraphics[width=0.235\textwidth, trim={2mm 2mm 2mm 2mm}, clip]
        {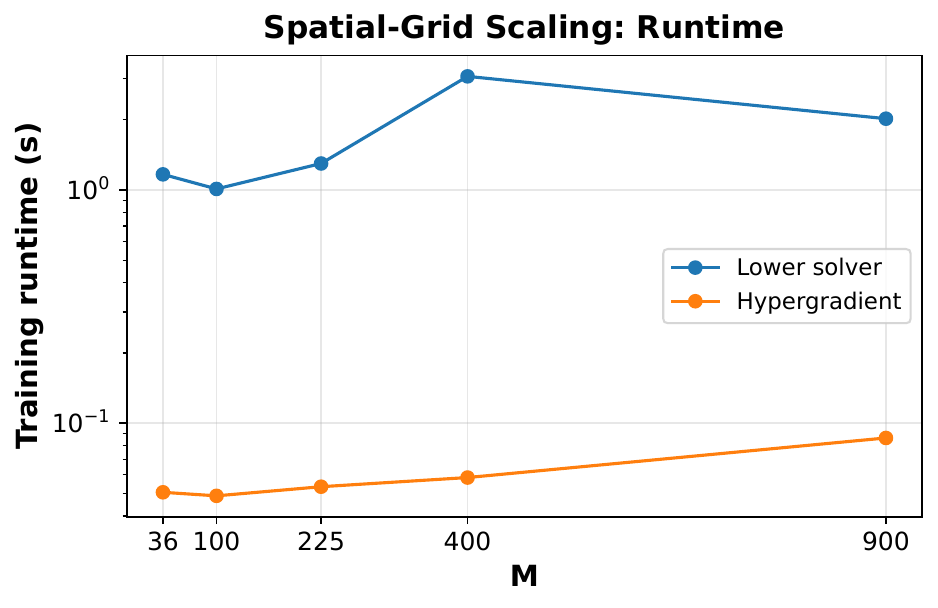}
        \label{fig:M_runtime}
    }
    \caption{Spatial-grid scaling under approximately fixed observation density. As $M$ increases from $36$ to $900$, the median inward gauge gap grows from $0.013$ to $0.100$, while KKT conditioning remains stable, the 95th-percentile hypergradient error stays below $4.4\times10^{-4}$, and hypergradient runtime grows modestly.}
    \label{fig:M_scaling}
\end{figure*}

\begin{figure*}[t]
    \centering
    \subfloat[\scriptsize Gauge gap.]{
        \includegraphics[width=0.24\textwidth, trim={2mm 2mm 2mm 2mm}, clip]
        {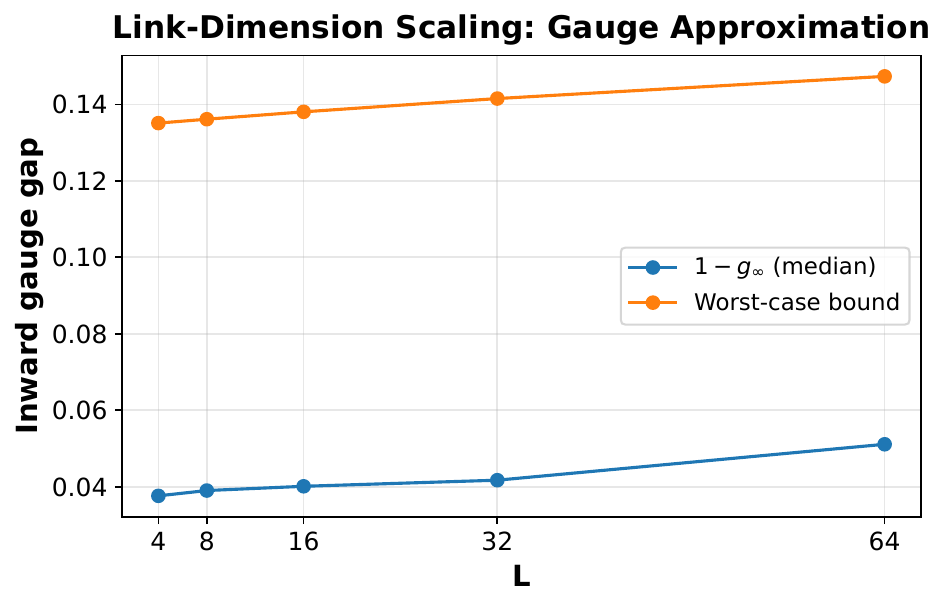}
        \label{fig:L_gap}
    }%\hfill
    \subfloat[\scriptsize KKT conditioning.]{
        \includegraphics[width=0.24\textwidth, trim={2mm 2mm 2mm 2mm}, clip]
        {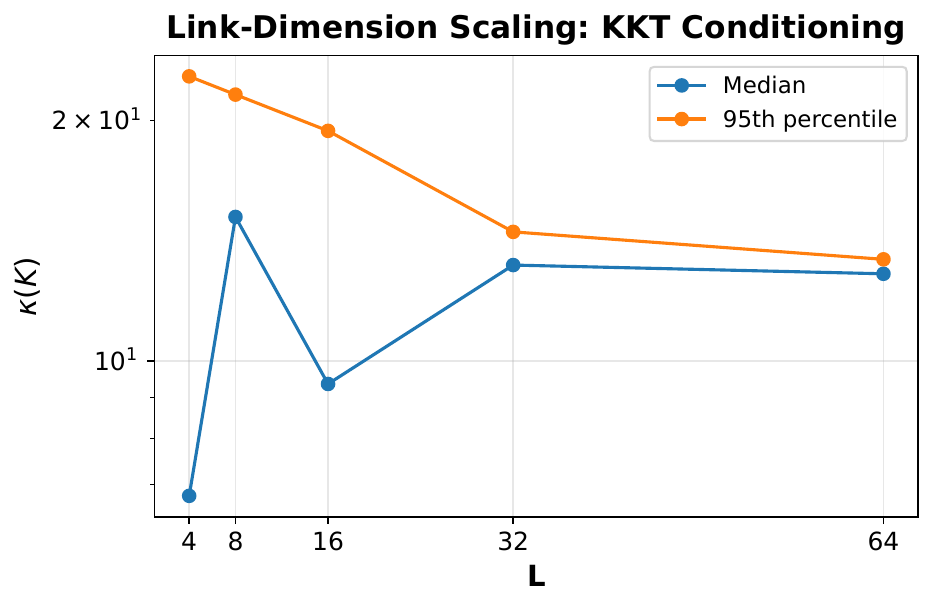}
        \label{fig:L_kappa}
    }
    \subfloat[\scriptsize Hypergradient error.]{
        \includegraphics[width=0.24\textwidth, trim={2mm 2mm 2mm 2mm}, clip]
        {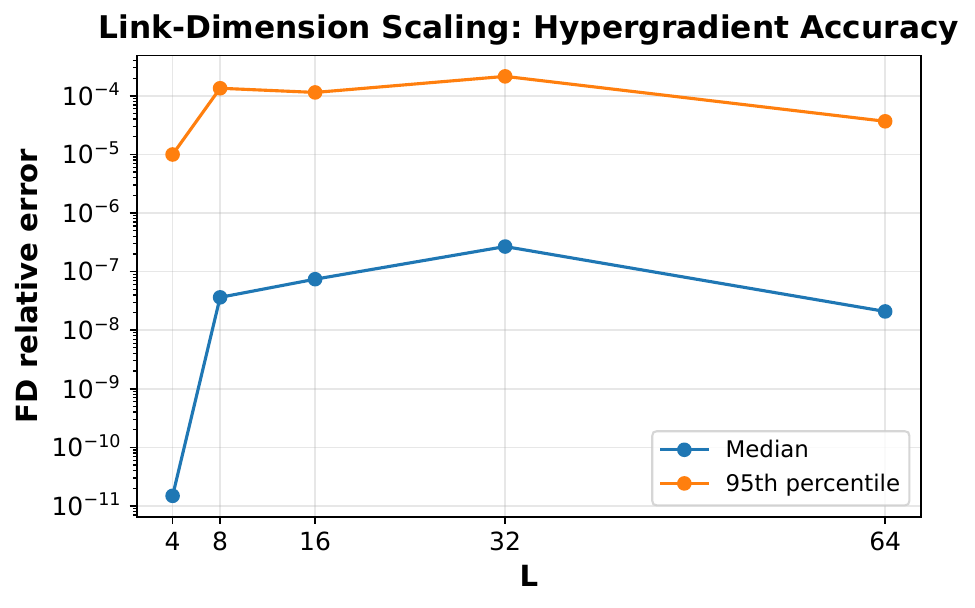}
        \label{fig:L_fd}
    }%\hfill
    \subfloat[\scriptsize Runtime.]{
        \includegraphics[width=0.235\textwidth, trim={2mm 2mm 2mm 2mm}, clip]
        {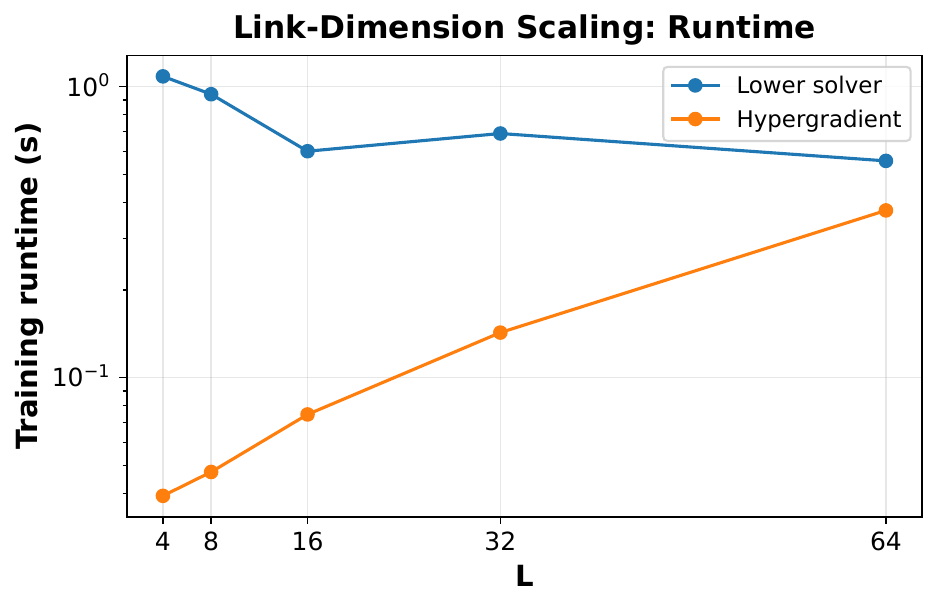}
        \label{fig:L_runtime}
    }
    \caption{Link-dimension scaling at $M=100$. Increasing $L$ from $4$ to $64$ increases the median inward gauge gap only from $0.038$ to $0.051$, while the KKT system remains well conditioned and the 95th-percentile hypergradient error stays below $2.2\times10^{-4}$.}
    \label{fig:L_scaling}
\end{figure*}

\subsubsection{Smoothing-Order Sensitivity}
\label{subsubsec:smoothing_order}
Fig.~\ref{fig:r_sensitivity} evaluates the sensitivity to $r\in\{8,16,24,32,48\}$. Increasing $r$ substantially tightens the smooth approximation: the median inward gauge gap decreases from $0.329$ at $r=8$ to $0.146$, $0.085$, $0.056$, and $0.030$ at $r=16$, $24$, $32$, and $48$, respectively. Across all tested orders, the median gap remains well below the analytical worst-case bound, which decreases from approximately $0.50$ to $0.11$. This tighter approximation comes at a moderate conditioning cost. The median KKT condition number increases from approximately $6.3$ at $r=8$ to $9.9$ at $r=48$, while the 95th percentile rises from $6.6$ to $26$, indicating no severe ill-conditioning in the tested configurations. The median relative hypergradient error against finite differences remains on the order of $10^{-8}$--$10^{-7}$ across all orders. The 95th-percentile error peaks at approximately $6.5\times10^{-4}$ at $r=24$, before decreasing to $2\times10^{-4}$ at $r=32$ and approximately $10^{-6}$ at $r=48$. Meanwhile, the hypergradient computation time remains nearly constant at $0.07$--$0.08$~s, whereas the lower-solver runtime increases from approximately $0.4$~s at small $r$ to nearly $1$~s at $r=48$. We therefore choose $r=32$ as a practical tradeoff, achieving a median gauge gap of $0.056$ while maintaining moderate KKT conditioning, accurate hypergradients, and lower computational cost than $r=48$.

\subsubsection{Spatial-Grid Scalability}
\label{subsubsec:spatial_grid_scalability}
Fig.~\ref{fig:M_scaling} evaluates $M\in\{36,100,225,400,900\}$ under approximately fixed observation density. The median inward gauge gap increases from $0.013$ at $M=36$ to $0.039$, $0.057$, $0.077$, and $0.100$ as the grid is refined. This increase is expected because a fixed-order smooth norm aggregates more spatial constraints. Even at $M=900$, the median gap remains substantially below the corresponding analytical worst-case bound of approximately $0.192$. KKT conditioning remains stable across the tested grid sizes: the median condition number ranges from approximately $15$ to $21$, while the 95th percentile stays within $20$--$25$. Hypergradient accuracy is also preserved, with the 95th-percentile relative error against finite differences remaining below $4.4\times10^{-4}$ and the median error not exceeding approximately $1.5\times10^{-4}$. The hypergradient runtime increases only from about $0.05$~s at $M=36$ to $0.09$~s at $M=900$. This mild dependence on $M$ is consistent with the bordered adjoint system having dimension $L+1$, independent of the number of spatial constraints. The lower-solver runtime varies nonmonotonically between approximately $1$ and $3$~s, consistent with variations in the number of accepted outer-direction updates across instances. Overall, CartoPower maintains stable numerical conditioning, accurate hypergradients, and modest computational costs for grids of up to $900$ protected locations.

\subsubsection{Link-Dimension Scalability}
\label{subsubsec:link_dimension_scalability}
Fig.~\ref{fig:L_scaling} evaluates $L\in\{4,8,16,32,64\}$ at $M=100$. The median inward gauge gap grows only mildly, from $0.038$ at $L=4$ to $0.039$, $0.040$, $0.042$, and $0.051$ at $L=8$, $16$, $32$, and $64$, respectively. These values remain well below the analytical worst-case bound, which increases slightly from approximately $0.135$ to $0.147$. The bordered KKT system remains well conditioned as the decision dimension grows: its 95th-percentile condition number decreases from approximately $22.5$ at $L=4$ to $13.3$ at $L=64$, while the median remains below approximately $15$. Hypergradient accuracy is also preserved, with the median relative error against finite differences below $3\times10^{-7}$ and the 95th percentile below $2.2\times10^{-4}$ across all tested link dimensions. As expected, hypergradient runtime increases with the KKT-system dimension, from approximately $0.04$~s at $L=4$ to $0.4$~s at $L=64$. In contrast, the lower-solver runtime ranges from approximately $0.5$ to $1.1$~s, showing no systematic increase over the tested range. These results demonstrate stable numerical conditioning and accurate hypergradients for up to $64$ simultaneously optimized links.

\section{Conclusion}
\label{sec:conclusion}
This paper proposed CartoPower, a bilevel decision-focused spectrum-cartography framework for robust spatial interference management in LEO satellite networks. CartoPower trains propagation and uncertainty fields through downstream power-allocation decisions, balancing weighted sum rate and reference-field protection under measurement consistency. For the nonconvex lower level, we developed a smooth gauge reformulation and a feasibility-preserving fixed-point solver whose iterates have stationary accumulation points for the smooth problem under stated conditions. A bordered KKT adjoint system enables implicit differentiation without iteration unrolling. Experiments demonstrated improved spatial protection over reconstruction-first cartography with marginal weighted sum-rate loss, accurate hypergradients, and numerical stability across the tested spatial-grid sizes and link dimensions. Future work will extend CartoPower to joint multi-slot cartography, beam scheduling, and power control.

% \section*{Acknowledgment}

% The preferred spelling of the word ``acknowledgment'' in America is without 
% an ``e'' after the ``g''. Avoid the stilted expression ``one of us (R. B. 
% G.) thanks $\ldots$''. Instead, try ``R. B. G. thanks$\ldots$''. Put sponsor 
% acknowledgments in the unnumbered footnote on the first page.

\bibliographystyle{IEEEtran}
\bibliography{CartoPower}

\end{document}